\documentclass{aa}
\usepackage{txfonts}
\usepackage{amsmath}
\usepackage{color}
\usepackage{xcolor}
\usepackage[normalem]{ulem}
\usepackage{multicol}
\usepackage[colorlinks=true,citecolor=blue,linkcolor=blue]{hyperref}
\usepackage{textcomp}
\usepackage{subcaption}
\usepackage{graphicx}
\usepackage{float}
\usepackage{placeins}
\usepackage{multirow}
\usepackage{changepage}
\usepackage{colortbl}
\usepackage{amsfonts}
\usepackage{booktabs}
\usepackage{siunitx}
\usepackage{amssymb}
\usepackage{enumitem}
\usepackage{multirow}
\usepackage{gensymb}
\usepackage{textcomp}
\usepackage{upgreek}
\usepackage{stfloats}
\usepackage{xspace}
\newcommand{\Euclid}{\textit{Euclid}\xspace}
\usepackage{listings}
\author{
J.M.G.H.J. de Jong\inst{\ref{inst:Leiden},\ref{inst:Astron}} 
\and J.W. Petley\inst{\ref{inst:Leiden},\ref{inst:ST}}
\and R.J. van Weeren\inst{\ref{inst:Leiden}}
\and S. Visser\inst{\ref{inst:Leiden}}
\and M. Bondi\inst{\ref{inst:INAF}}
\and L.K. Morabito\inst{\ref{inst:Durham},\ref{inst:Durham2}}
\and A. Ahmadi\inst{\ref{inst:Astron}}
\and A. Botteon\inst{\ref{inst:INAF}}
\and E.L. Escott\inst{\ref{inst:CSIRO}}
\and D.V. Lal\inst{\ref{inst:pune},\ref{inst:Leiden}}
\and A. R. Offringa\inst{\ref{inst:Astron},\ref{inst:Kapteyn}}
\and J.B.R. Oonk\inst{\ref{inst:surf},\ref{inst:Leiden}}
\and H.J.A. R\"ottgering\inst{\ref{inst:Leiden}}
\and T.W. Shimwell\inst{\ref{inst:Astron},\ref{inst:Leiden}}
\and F.~Sweijen\inst{\ref{inst:Durham}}
}

\institute{
Leiden Observatory, Leiden University, PO Box 9513, 2300 RA Leiden, The Netherlands\relax\label{inst:Leiden} 
\and 
ASTRON, The Netherlands Institute for Radio Astronomy, Postbus 2, 7990 AA Dwingeloo, The Netherlands\relax\label{inst:Astron}
\and
Science [\&] Technology BV, Olof Palmestraat 14, 2616 LR Delft, The Netherlands\relax\label{inst:ST}
\and
INAF, Istituto di Radioastronomia, Via Piero Gobetti 101, 40129 Bologna, Italy\relax\label{inst:INAF}
\and
Centre for Extragalactic Astronomy, Department of Physics, Durham University, Durham, DH1 3LE, UK\relax\label{inst:Durham} 
\and 
Institute for Computational Cosmology, Department of Physics, Durham University, South Road, Durham DH1 3LE, UK\relax\label{inst:Durham2}
\and 
Australia Telescope National Facility, CSIRO, Space and Astronomy, PO Box 1130, Bentley, WA 6102, Australia \relax\label{inst:CSIRO}
\and
National Centre for Radio Astrophysics - Tata Institute of Fundamental Research, Post Box 3, Ganeshkhind P.O., Pune 411007, India\relax\label{inst:pune}
\and
Kapteyn Astronomical Institute, University of Groningen, PO Box 800, 9700 AV Groningen, The Netherlands\relax\label{inst:Kapteyn}
\and
SURF/SURFsara, Science Park 140, 1098 XG Amsterdam, The Netherlands\relax\label{inst:surf} 
}

\begin{document}

\title{Deep sub-arcsecond wide-field LOFAR imaging of the \Euclid Deep Field North}


\begin{abstract} 
    {Here we release deep sub-arcsecond wide-field radio images of the \Euclid Deep Field North (EDFN), based on 56~hours of LOw Frequency ARray (LOFAR) High-Band Antenna (HBA) observations in the 120--168~MHz band with baselines up to 1980~km. The highest resolution image reaches a central point-source sensitivity of 10.9~$\upmu$Jy~beam$^{-1}$ at 0.33\arcsec$\times$0.39\arcsec\ resolution, making it one of the deepest sub-arcsecond wide-field radio images to date. By combining source detections from our images at (sub-)arcsecond resolutions with a recently released 6\arcsec\ LOFAR catalogue, we identified 37\,791 unique sources over an area of 6.3~deg$^{2}$. After astrometric correction, we find median offsets between our source positions and those of \Euclid\ Q1 are $\Delta$RA=$-7.7\pm55.1$~mas and $\Delta$DEC=$1.4\pm60.0$~mas, which enables accurate cross-matching between optical/near-infrared host galaxies and radio components. We also align the polarisation angles across our seven individual observations and detect three known linearly polarised sources. The instrumental leakage of Stokes I into linear polarisation is 0.29\% at the position of the leakage calibrator and increases to 0.76\% at a distance of 1.5\,deg from the calibrator, owing to residual direction-dependent effects. The LOFAR EDFN images presented here will be followed by progressively wider and deeper observations, with the LOFAR2.0-era goal of imaging 3200\,hours of data to reach an anticipated area-weighted 2~$\upmu$Jy~beam$^{-1}$ point-source sensitivity over the central 3.7~deg$^{2}$.}

    \maketitle

\end{abstract}

\section{Introduction}

The \Euclid mission \citep{laureijs2011, euclid} is surveying a large fraction of the extragalactic sky at optical and near-infrared wavelengths with sub-arcsecond resolution, including three deep fields \citep{euclid2025}. One of these is the \Euclid Deep Field North (EDFN), a 20~deg$^2$ field centred near the north ecliptic pole (RA=269.73~deg, Dec=66.02~deg). Deep low-frequency radio observations complement \Euclid by tracing star-formation and active galactic nuclei (AGN) without dust obscuration \citep[e.g.][]{condon1992, cochrane2023}. Combining these observations enables the identification of radio source counterparts, the characterisation of their host galaxies, and the investigation of the physical processes powering their radio emission \citep[e.g.][]{bisigello2025, magliocchetti2025, euclidlofar2026, hardcastle2026}. These studies benefit from comparable angular resolutions across the radio and optical/near-infrared data. High-resolution radio observations also facilitate the identification of individual radio source components and help separate emission associated with star-formation from that powered by AGN \citep{morabito2022a, morabito2025}.

The LOw Frequency ARray \citep[LOFAR;][]{haarlem2013} is the only instrument that has the capability to perform sub-arcsecond resolution imaging at low radio frequencies \citep[e.g.][]{varenius2015,varenius2016,morabito2022}. By including all LOFAR stations across the European continent, the array currently has baselines of up to $\sim$1980~km, enabling sub-arcsecond imaging of fields spanning several deg$^2$ in the 120--168~MHz band \citep{sweijen2022, dejong2024a, escott2026}. This opens up a parameter space that was inaccessible at these frequencies until a few years ago, enabling a wide range of scientific applications \citep[for a review, see][]{morabito2025a}. 

Several recent developments have mitigated a large part of the technical and computational bottlenecks for sub-arcsecond wide-field imaging with LOFAR \citep{morabito2022, sweijen2022, dejong2024a, dejong2025, dejong2025b}, which recently led to the deepest low-frequency radio image obtained to date \citep[5.3~$\upmu$Jy~beam$^{-1}$ at 0.33\arcsec$\times0.39$\arcsec;][]{dejong2026} of the European Large Area ISO Survey-North 1 \citep[ELAIS-N1;][]{oliver2000} deep field. Recent work by \cite{vanweeren2026} also introduced a strategy for accurate deep polarisation imaging at sub-arcsecond resolution by aligning polarisation angles across different observations of the same field of view (FoV). 
These advances make it possible to complement the existing deep wide-field 6\arcsec~LOFAR high-resolution images and catalogues of the EDFN \citep[][Shimwell et al. subm.]{bondi2024} with deeper sub-arcsecond resolution images covering the central 2.5$\times$2.5~deg$^2$ of their FoV.

In this work, we present deep 144~MHz sub-arcsecond images and a multi-resolution source catalogue of the EDFN, based on 56~hours of LOFAR data. This extends the LOFAR high-resolution deep fields to a fourth field \citep{sweijen2022,dejong2024a,escott2026}. 
The EDFN is covered by the first \Euclid Quick Data Release \citep[Q1;][]{euclidq1}, and it is also included in the first major public \Euclid data release \citep[DR1;][]{2026arXiv261116510E}, which provides a deeper image of the field. These make our 0.3\arcsec\ LOFAR images and catalogue directly usable alongside \Euclid data in the EDFN.

The remainder of this paper is structured as follows. In Section~\ref{sec:observations} we describe the selection of the observations, calibration, imaging, and cataloguing. This is followed by Section~\ref{sec:dataquality} where we discuss astrometry and polarimetry. An outlook on future work is provided in Section~\ref{sec:future} and our work is concluded in Section~\ref{sec:conclusions}.

\section{Observations and data reduction}\label{sec:observations}

The images and catalogues released in this work were produced using standard LOFAR processing pipelines. In this section, we briefly describe the data selection, calibration, imaging, and cataloguing.

\subsection{Data}

The data processed in this work were part of the LOFAR Galaxy Cluster Deep Field dataset, containing nine 8-hour observations from the \texttt{LC12\_027} project (PI: R.J. van Weeren). These observations placed one LOFAR beam on the EDFN \citep{bondi2024} and a second on the galaxy cluster Abell 2255 \citep{botteon2022, rubeis2025a, rubeis2026}. Another set of deeper observations on these fields has also been recorded (\texttt{LT16\_005}) and the results on Abell~2255 have been recently published in the LOFAR Galaxy Cluster Ultra-Deep Field \citep{botteon2026}. The observations of the wider EDFN area from this project will be included in future releases (see Section~\ref{sec:future}).

From the nine observations from the \texttt{LC12\_027} project, we discarded two observations, of which one observation (\texttt{L746866}) was discarded because its RMS noise at 6\arcsec\ was elevated by nearly a factor of two \citep{bondi2024}, while another (\texttt{L728076}) showed noisy calibration solutions for the international stations during direction-independent (DI) calibration and failed to converge under our optimised calibration strategy (see Appendix \ref{sec:calibration}). This leaves us with seven observations, which corresponds to the same selection as \citet{rubeis2025a}, who rejected the corresponding observations of their Abell~2255 beam.

Table \ref{table:metadata} lists the observation IDs, calibrator IDs, observing dates, and number of stations for our 7 observations of the EDFN (RA=269.72~deg, Dec=66.01~deg). Each observation lasted 8 hours, was centred at 144~MHz with a bandwidth of 48~MHz, and had a data resolution of 1~sec and 12.21~kHz. The calibrator IDs correspond to 10~min scans of the calibrator sources 3C~48 or 3C~295. Based on the Initial Calibration pipeline \citep[\texttt{LINC};][]{vanweeren2016, gasperin2019} calibration solution plots, 3C~295 was the best calibrator for all observations except L733079, for which 3C~48 was chosen instead.

\begin{table}[htbp]
\caption{Metadata from the 7 EDFN observations used in this paper.}
\centering
\begin{tabular}{l c c c} \toprule
    \textbf{Observ. ID} & \textbf{Calibrator ID} & \textbf{Observ. date} & \textbf{Stations (int)} \\ \midrule
        \textbf{L720380} & L720374 & 08-06-2019 & 74 (13) \\
        \textbf{L725456} & L725450 & 23-06-2019 & 74 (13) \\
        \textbf{L726710} & L726704 & 29-06-2019 & 70 (12) \\
        \textbf{L727112} & L727106 & 04-07-2019 & 74 (12) \\
        \textbf{L733079} & L733083 & 10-08-2019 & 69 (13) \\
        \textbf{L747615} & L747609 & 04-10-2019 & 69 (11) \\
        \textbf{L751368} & L751362 & 15-11-2019 & 74 (12) \\
   \bottomrule
\end{tabular}
\tablefoot{All observations correspond to the project \texttt{LC12\_027} (P.I. van Weeren). The IDs are the data identities from the LOFAR long-term archive. All calibrator IDs correspond to source 3C~295, except the one for L733079, which corresponds to source 3C~48. The reported numbers of stations correspond to the data after flagging.}
\label{table:metadata}
\end{table}

\subsection{Calibration and imaging}

To calibrate the visibility data, we adopted the strategy of \citet{dejong2024a, dejong2025b}. This uses \texttt{LINC}, the \texttt{DDF}-pipeline \citep{tasse2014, tasse2014b, tasse2018, tasse2021, smirnov2015},\footnote{\url{https://github.com/mhardcastle/ddf-pipeline}} self-calibration with \texttt{facetselfcal} \citep{vanweeren2021},\footnote{\url{https://github.com/rvweeren/lofar_facet_selfcal}} and workflows from \texttt{PILOT} (van der Wild et al. subm.),\footnote{\url{https://github.com/LOFAR-VLBI/pilot}} with manual adjustments to the international-station calibration described in Appendix~\ref{sec:calibration}.

\begin{figure}
 \centering
\includegraphics[width=1\linewidth]{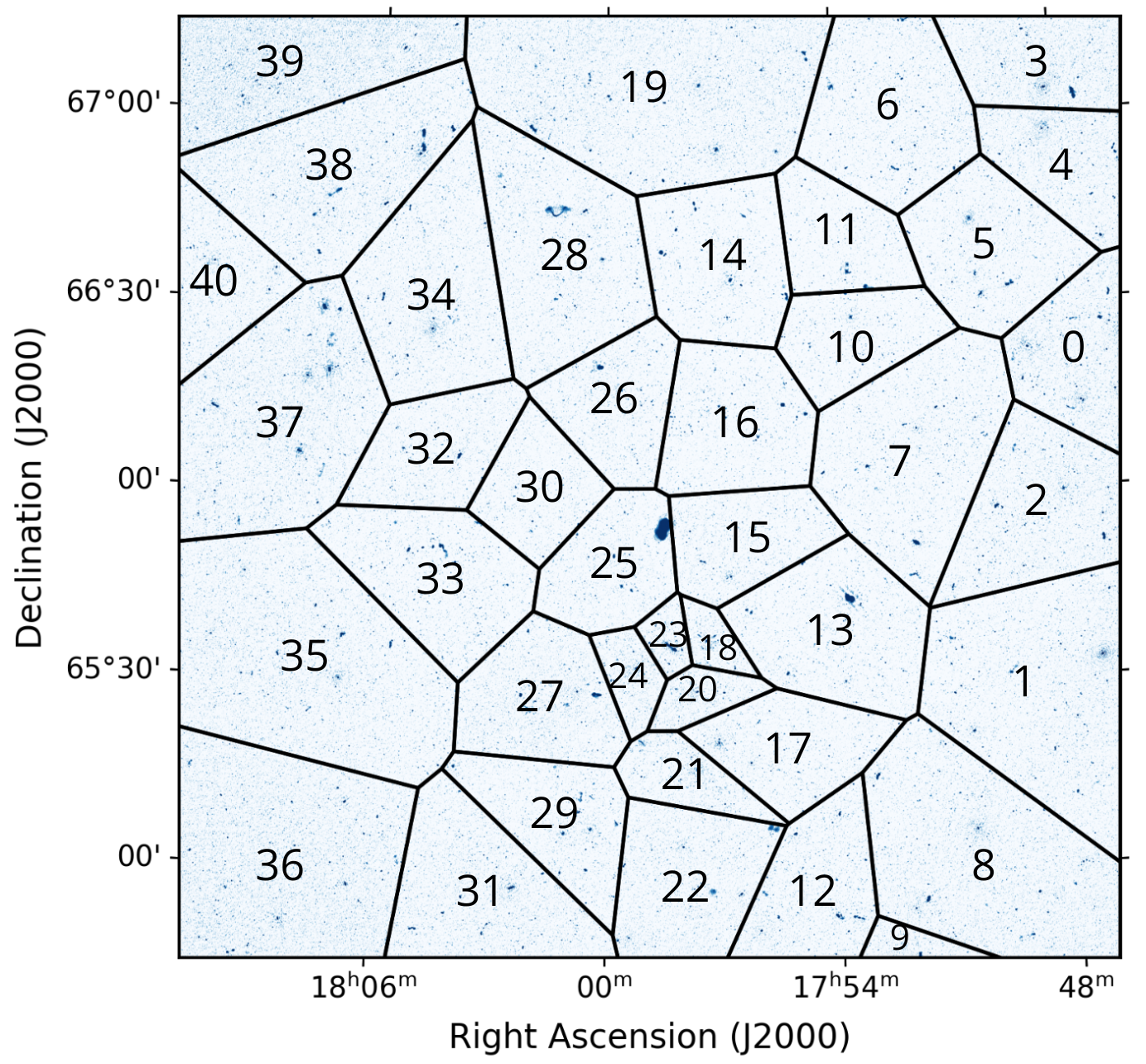}
  \caption{Facet-layout of the LOFAR FoV of the EDFN with corresponding facet numbers.}
\label{fig:facetlayout}
\end{figure}

The directions that were selected during the DD-calibration with \texttt{PILOT} split the FoV into 41 facets, as shown in Figure \ref{fig:facetlayout}. This layout is based on a Voronoi tessellation \citep{schwab1984, vanweeren2016}, where each facet has its own calibration solutions derived from a corresponding bright compact calibrator source within the facet.
These facets were imaged individually after combining the corresponding calibrated visibility data from the 7 observations into one dataset per facet, using sidereal visibility averaging \citep[SVA;][]{dejong2025}. This reduces the data volume and imaging cost by averaging visibilities with similar baseline coordinates. Imaging was then performed with \texttt{WSClean} \citep{wsclean,offringa2017}, using the \texttt{wgridder} module \citep{arras2021,ye2022}. The relevant imaging parameters for this workflow are discussed in \cite{dejong2024a}.

As was done for other data releases \citep[e.g.][]{dejong2024a, escott2026}, we imaged all facets at different resolutions, using Gaussian tapers of 0.3\arcsec, 0.6\arcsec, and 1.2\arcsec. Each resolution offers a different trade-off between point-source and surface brightness sensitivity, which makes combining them valuable (see Section~\ref{sec:catalogue}). Throughout this paper, 0.3\arcsec, 0.6\arcsec, and 1.2\arcsec\ are used as labels referring to the different resolutions reached with the different tapers. The actual restoring beams of each facet, as fitted by \texttt{WSClean}, are listed together with the RMS noise in Appendix~\ref{sec:facetinformation}.
At all three resolutions, the restoring beam and RMS noise increase for facets towards the edge of the field, as the narrower primary beams of the international stations reduce the effective weight of the longest baselines in the outer facets.
The best point source sensitivity, 10.9 $\upmu$Jy~beam$^{-1}$, is found at 0.33\arcsec$\times0.39$\arcsec\ in the central facet 15. This is a comparable point source sensitivity to confusion-limited imaging of 500~hours of LOFAR observations with the Dutch stations \citep{shimwell2025}, and is better than the sensitivity in the EDFN field at 6\arcsec~(Shimwell et al. subm.), imaged with 310~hours and reaching 19.9~$\upmu$Jy~beam$^{-1}$.

After imaging, we also created mosaics of the full FoV with \texttt{SWarp} \citep{swarp} at resolutions of 0.35\arcsec$\times$0.41\arcsec, 0.58\arcsec$\times$0.64\arcsec, and 1.1\arcsec$\times$1.5\arcsec, chosen to be representative of the typical facet rather than of the largest native beam. As the common restoring beam is smaller than the native beam for many facets (see Appendix~\ref{sec:facetinformation}), the mosaics are intended for visualisation only, consistent with previous LOFAR sub-arcsecond deep-field releases \citep{sweijen2022, dejong2024a, dejong2026, escott2026}. All catalogues and quantitative measurements are based on the individual facet images at their native resolution, which we release alongside the mosaics. Users who require a uniform resolution can convolve the released facet images to any common beam.

\begin{figure*}
 \centering
\includegraphics[width=0.95\linewidth]{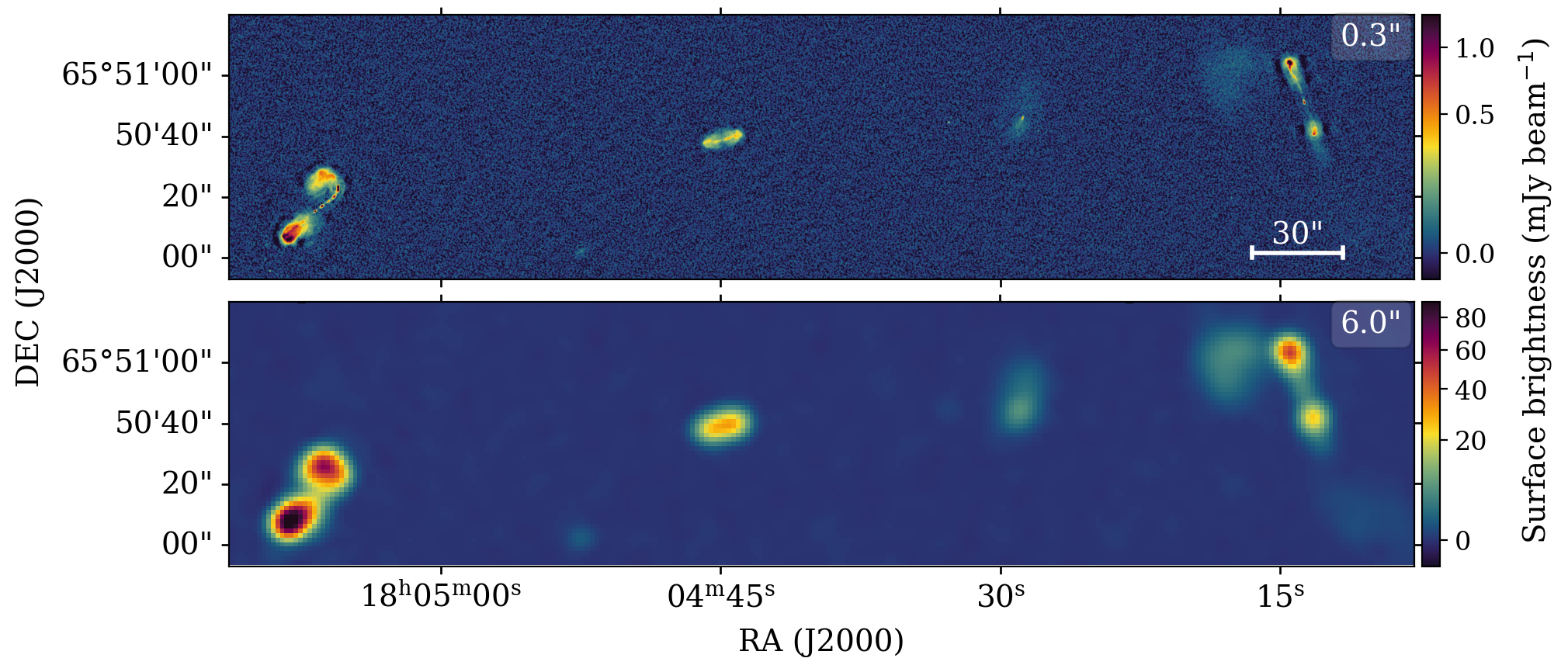}
  \caption{Comparison between 0.35\arcsec$\times0.41$\arcsec\ (labelled by 0.3\arcsec) and 6\arcsec\ resolutions for an extended sky area in facet 33 (see Figure \ref{fig:facetlayout}). The 6\arcsec~image is taken from \cite{bondi2024}. The colour map was generated with \texttt{CMasher} \citep{cmasher}.}
\label{fig:rescomparison_larger}
\end{figure*}

\begin{figure}[htbp]
 \centering
\includegraphics[width=0.95\linewidth]{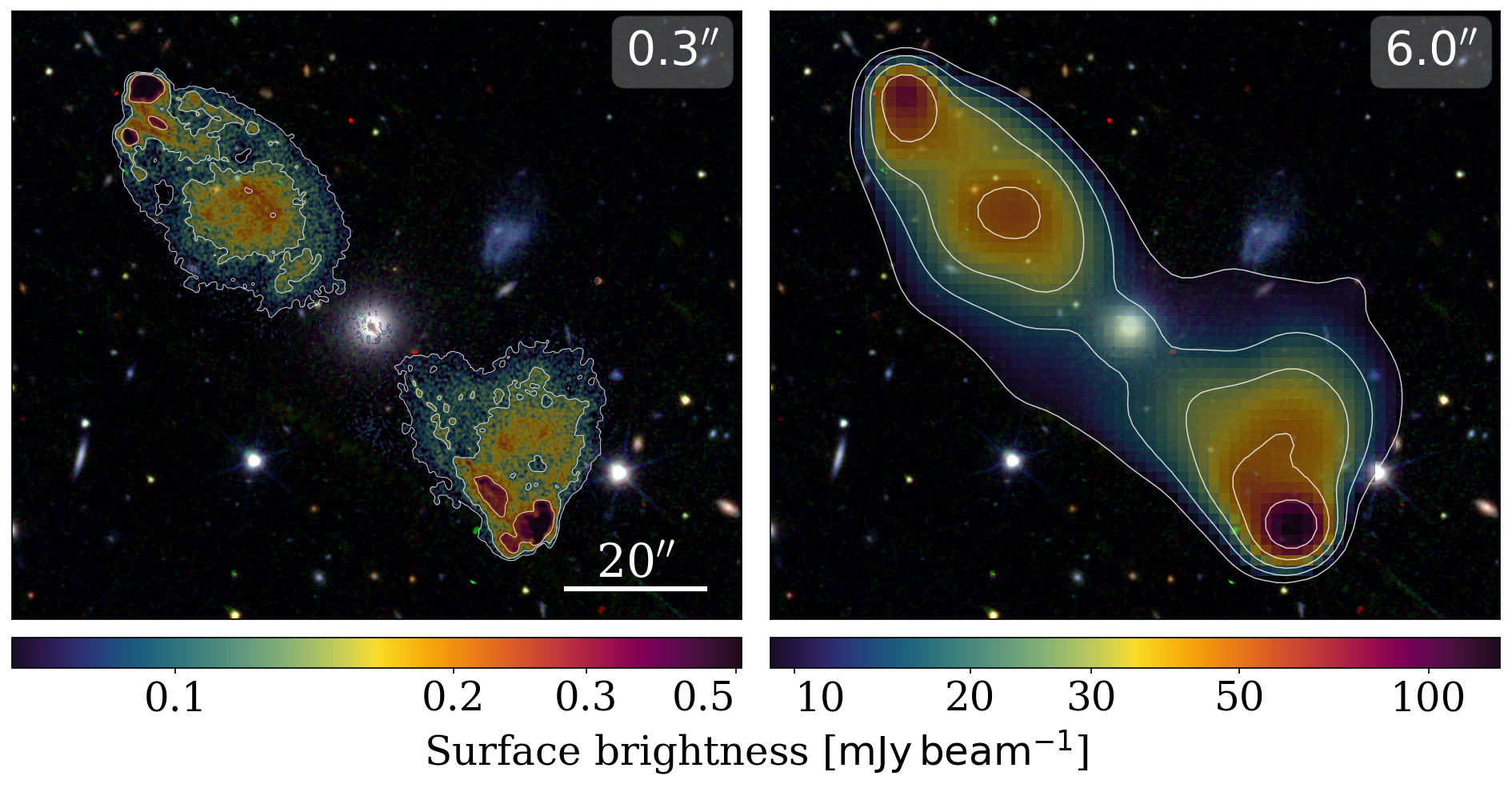}
\includegraphics[width=0.95\linewidth]{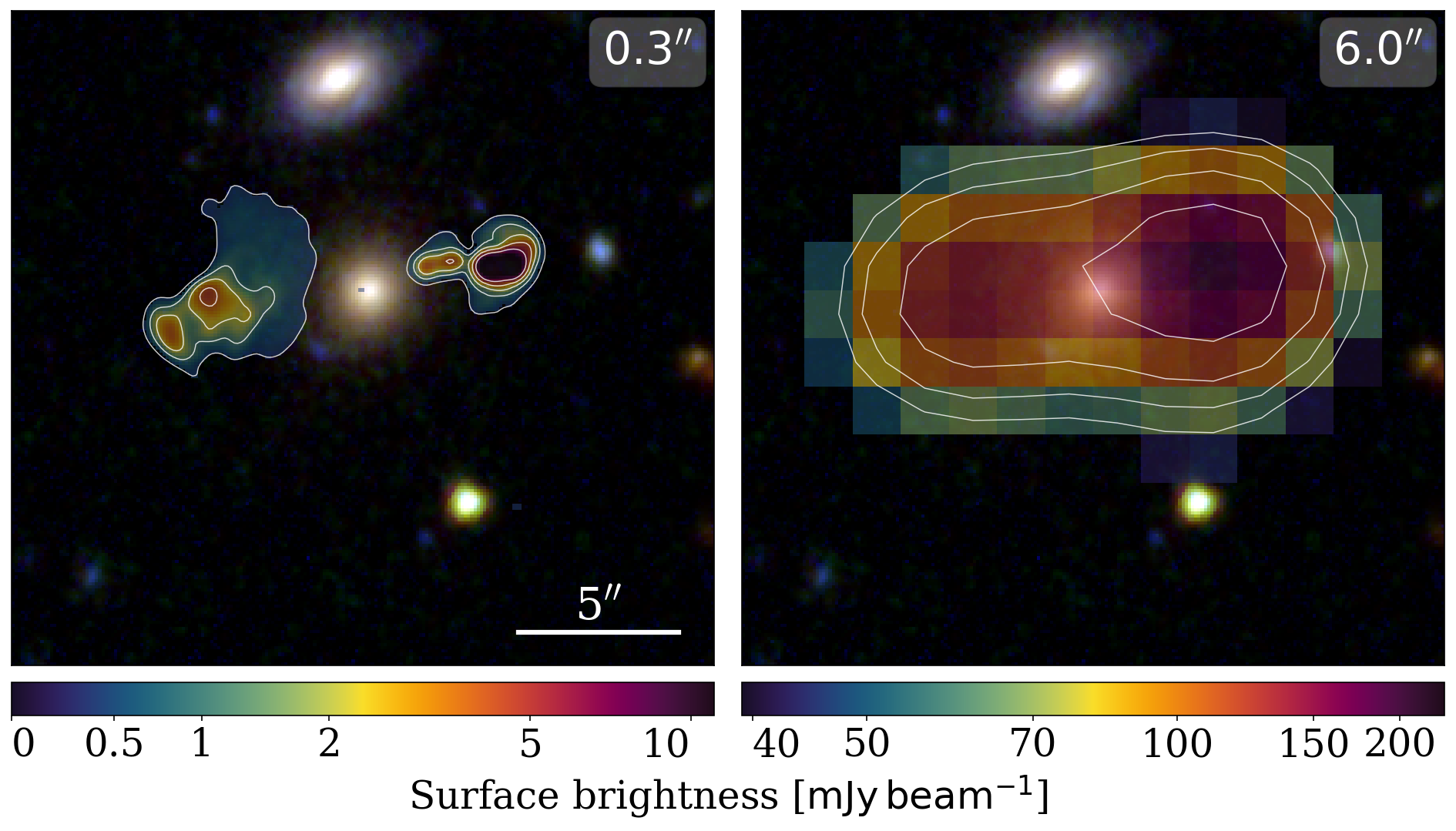}
\includegraphics[width=0.95\linewidth]{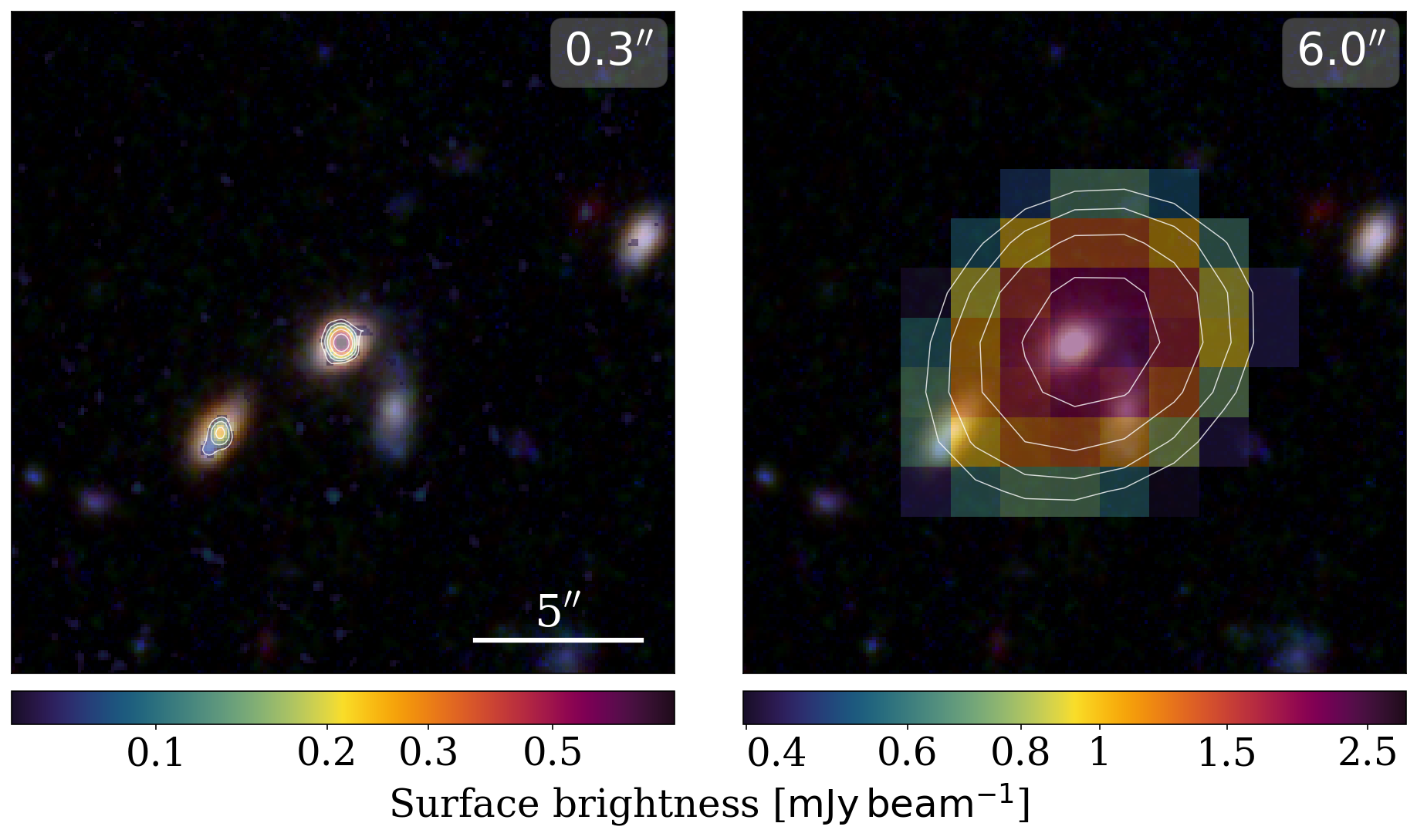}
  \caption{\Euclid RGB images of various sources, overlaid with LOFAR 144 MHz emission at 0.3\arcsec\ (\textit{left}) and 6.0\arcsec\ (\text{right}) resolution from \cite{bondi2024}. Radio contours start at 3$\sigma$. The colour map for radio emission was generated with \texttt{CMasher} \citep{cmasher} and Euclid RGB images made use of \texttt{Azulero} \citep{euclidRGB}.}
\label{fig:euclidlofar_overlay}
\end{figure}

To illustrate the gain in resolving power, Figure~\ref{fig:rescomparison_larger} compares the 0.35\arcsec$\times0.41$\arcsec\ and 6\arcsec\ images over an extended sky area. In Appendix \ref{resolution_comparison} we display a few radio galaxies with comparisons over resolution and in Figure~\ref{fig:euclidlofar_overlay} we present several sources at 0.3\arcsec\ and 6\arcsec\ resolutions overlaid on \Euclid\ Q1 images. The first two rows show radio galaxies whose structure is far better resolved at 0.3\arcsec. Although the 6\arcsec\ images have better surface brightness sensitivity, these examples show that the 0.3\arcsec\ images still recover much of the extended emission. The third row demonstrates deblending of two star-forming galaxies from 6\arcsec~to 0.3\arcsec.

\subsection{Cataloguing}\label{sec:catalogue}

With images at multiple resolutions, we can produce source catalogues that each offer a different balance between point source  and surface brightness sensitivity. The highest resolutions resolve compact structures, while the lower resolutions recover diffuse extended emission. Combining these into a single multi-resolution catalogue therefore captures both the compact and extended emission of each source. 

Source detection was performed separately on each facet and at each angular resolution with \texttt{PyBDSF} \citep{mohan2015},\footnote{\url{https://pybdsf.readthedocs.io}} using the parameters from \citet{dejong2024a}.
The resulting catalogues were then combined with the inner 6.3~deg$^{2}$ of the 6\arcsec\ catalogue from Shimwell et al. (subm.) into a multi-resolution catalogue, following the method of \cite{dejong2026}. In brief, sources are cross-matched by position between each pair of resolutions, using the beam size of the lower resolution as the match radius. This is repeated starting from the 0.3\arcsec, 0.6\arcsec, and 1.2\arcsec\ catalogues to capture all combinations of resolutions, after which duplicate matches are removed, as are matches whose information is already contained in another row. Each row in the final catalogue thus contains a unique combination of matched detections across the four resolutions, with null entries for resolutions at which a source is not detected.

Sources with peak intensities below five times the local RMS are removed from the catalogue. This threshold prioritises reliability over completeness \citep{dejong2026}. As in previous data releases of the deep fields \citep[e.g.][]{sweijen2022, dejong2024a, escott2026}, and as shown in the upper block in Table~\ref{table:sourcecounts}, this criterion removes the largest fraction of \texttt{PyBDSF} detections from the 0.3\arcsec\ catalogue. This is due to the lower surface brightness sensitivity at this resolution, time and bandwidth smearing on the longest baselines towards the edge of the field and within facets \citep{sweijen2022, dejong2024a}, and the fact that more objects, such as star-forming galaxies, are resolved at sub-arcsecond resolution, which lowers their peak intensities \citep[e.g.][]{vanderwel2014, ward2024}. Some of the removed sources are recovered through their lower-resolution counterparts in the combined catalogue. Future work will aim to further improve cataloguing by mitigating (some of the) smearing effects and improve the balance between reliability and completeness.

\begin{table*}
\caption{Source counts at each resolution and in the combined multi-resolution catalogue.}
\centering
\begin{tabular}{llllll}
\toprule
 & \textbf{0.3\arcsec} & \textbf{0.6\arcsec} & \textbf{1.2\arcsec} & \textbf{6.0\arcsec} & \textbf{Combined} \\
\midrule
\multicolumn{6}{l}{\textit{\texttt{PyBDSF} detections}} \\
Gaussians & 33\,147 & 23\,116 & 19\,541 & 37\,408 & -- \\
Sources   & 29\,520 & 19\,968 & 16\,798 & 32\,968 & -- \\
\midrule
\multicolumn{6}{l}{\textit{After SNR $>$ 5 cut}} \\
Gaussians & 19\,083 & 17\,526 & 13\,785 & 32\,782 & -- \\
Rows & 16\,389 & 14\,925 & 11\,594 & 28\,909 & 38\,219 \\
Unique sources & 16\,373 & 14\,807 & 11\,300 & 28\,507 & 37\,791 \\
\quad Single   & 15\,278 & 13\,973 & 10\,452 & 25\,986 & -- \\
\quad Multiple & 1\,095  & 834     & 848     & 2\,521  & -- \\
Unique source density (deg$^{-2}$) & 2\,599 & 2\,350 & 1\,794 & 4\,525 & 5\,999 \\
\bottomrule
\end{tabular}
\tablefoot{The upper block lists all \texttt{PyBDSF} detections. The lower block lists the detections that remain after removing those with a peak intensity below five times the local RMS (SNR $<$ 5), together with the unique source density.}
\label{table:sourcecounts}
\end{table*}

\begin{figure}[htbp]
 \centering
\includegraphics[width=0.95\linewidth]{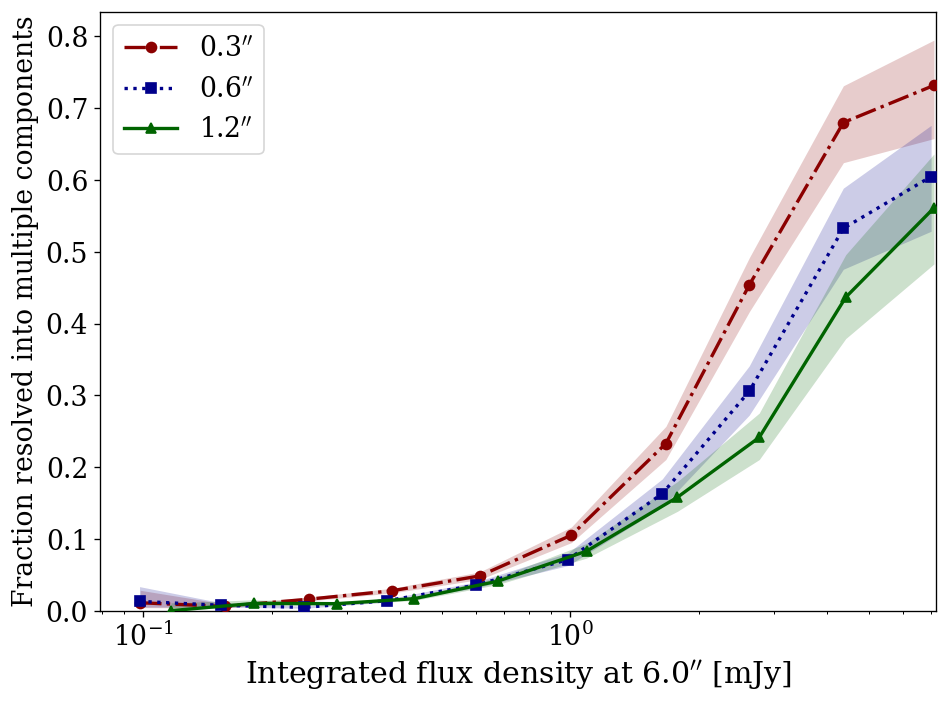}
\caption{Fraction of single-component 6\arcsec\ sources that break up into multiple sources or components for the 0.3\arcsec, 0.6\arcsec, and 1.2\arcsec~catalogues, as a function of 6\arcsec\ integrated flux density. Only sources detected at the higher resolution are included.}
\label{fig:morph_breakup}
\end{figure}

The lower block in Table \ref{table:sourcecounts} lists the final numbers of catalogue rows and unique sources, together with the source density for the unique sources across the FoV. 
We find a total of 37\,791 uniquely detected sources across the combined catalogues, which corresponds to one of the highest source counts for any single sub-arcsecond wide FoV image.
The number of rows and unique sources can differ because a single source can span multiple rows in the catalogues. For example, a source that appears as single component at lower resolution may be resolved into multiple components at higher resolution (see Figure \ref{fig:euclidlofar_overlay}), with each component subsequently listed as a separate row. 

To quantify how many of the radio sources detected at 6\arcsec\ break up into multiple components, either multiple distinct rows or identified by \texttt{PyBDSF} with \texttt{S\_Code} \texttt{M} or \texttt{C}, we plot in Figure~\ref{fig:morph_breakup} the fraction of 6\arcsec\ sources associated with multiple components at higher resolutions as a function of their integrated flux density. Below $\sim$0.5~mJy, fewer than 5\% of the sources break up at any resolution, consistent with the faint population being dominated by single component star-forming galaxies \citep{best2023}. Above $\sim$1~mJy, the fractions rise steeply and the three resolutions diverge, as brighter sources are more often associated with extended jets and lobes that scatter into multiple components. This shows that a substantial fraction of bright sources classified as single-component at 6\arcsec\ have complex morphologies.

\section{Astrometric and polarimetric alignments}\label{sec:dataquality}

After data reduction and imaging, the visibility and image data can be further improved in terms of flux density scale, astrometry, and polarimetry. The flux density scale alignment followed the same method as in \citet{dejong2026}, and we include it in Appendix \ref{sec:fluxscale}. The astrometric and polarisation angle alignments are discussed below.

\subsection{Astrometry}

Precise astrometry is essential for cross-matching with \Euclid. The astrometry of the sources in our radio images is in particular affected by systematic errors from the DI sky models and by residual phase errors from DD calibration. We therefore first derive a global astrometric correction across the FoV to compensate for offsets introduced during DI calibration, followed by facet-by-facet corrections for residual phase drifts from DD calibration. The errors reported in this subsection are the scaled median absolute deviation (SMAD).

\begin{figure}[htbp]
 \centering
\includegraphics[width=0.49\linewidth]{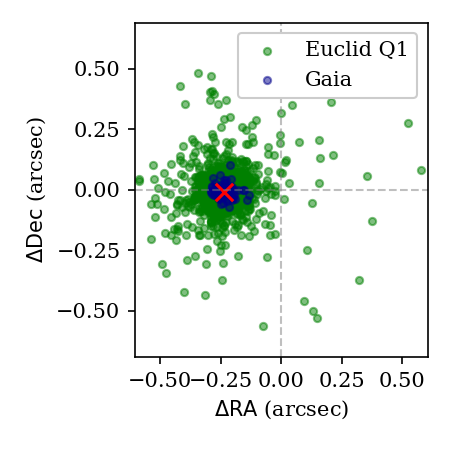}
\includegraphics[width=0.49\linewidth]{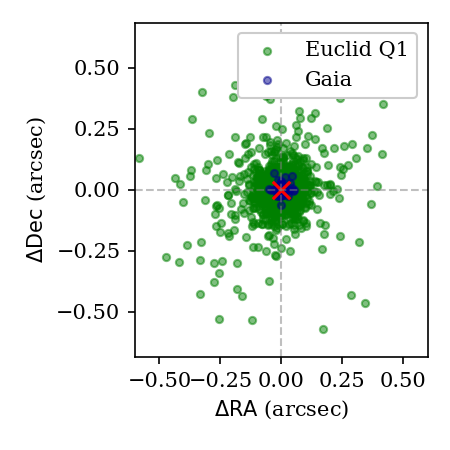}
  \caption{Astrometric offsets between our 0.3\arcsec~LOFAR detections and the \textit{Gaia} DR3 quasars (in blue) and with the \Euclid\ Q1 sources (in green), before (\textit{left}) and after (\textit{right}) astrometric correction. The red crosses in both panels highlight the median astrometric offsets. Offsets are defined as $\Delta\mathrm{RA} = \mathrm{RA}_{\rm ref} - \mathrm{RA}_{\rm LOFAR}$ and $\Delta\mathrm{DEC} = \mathrm{DEC}_{\rm ref} - \mathrm{DEC}_{\rm LOFAR}$.}
\label{fig:astrocorr}
\end{figure}

Given the sub-mas astrometric accuracy of \textit{Gaia} for extragalactic sources \citep{gaiadr2accuracy}, we cross-match our source positions with those from the \textit{Gaia} quasar catalogue of \cite{yuming2024}, which contains quasars from \textit{Gaia} DR3 \citep{gaiadr3}. We retain sources with a quasar classification probability of $p_{\text{QSO}}\geq0.95$, leaving us with 415 sources within our FoV. We select high-SNR compact sources detected in the 0.3\arcsec\ catalogue by requiring peak intensities of at least 10 times the local RMS and peak-to-integrated flux density ratios of at least 0.5, as determined by \texttt{PyBDSF}. We use a radius of 0.6\arcsec~for cross-matching, which is about twice the beam size. This cross-match yields 68 matches. We find a median positional offset of $\Delta$RA=$-235.0\pm33.4$~mas and $\Delta$DEC=$-7.5\pm24.0$~mas, as shown in the left panel of Figure~\ref{fig:astrocorr}. This figure also shows the astrometric offsets between our LOFAR detections and sources from \Euclid\ Q1 \citep{euclidq1}, where we selected extragalactic sources detected by \Euclid's VIS instrument \citep{euclidvis}, using the query provided in Appendix \ref{app:euclid_query}. With 1139 cross-matches we find a median positional offset of $\Delta$RA=$-243.5\pm62.0$~mas and $\Delta$DEC=$-8.0\pm55.2$~mas, which is consistent with the offsets relative to \textit{Gaia}.

We use the median offset relative to the \textit{Gaia} quasars to apply a global correction, which removes the astrometric offset introduced mainly during DI calibration. We then perform facet-by-facet corrections, similar to \citet{dejong2026}, to correct for residual offsets introduced during DD calibration, using the median offset relative to \textit{Gaia} quasar positions wherever they are available within a facet. Facets 9, 12, 17, 20, 21, 23, 32, 36, and 38 (see Figure \ref{fig:facetlayout}) contain no \textit{Gaia} quasar counterparts. For these, we use the host-galaxy catalogue of \cite{bisigello2025}. Their catalogue contains cross-matches between the 6\arcsec\ LOFAR sources from \cite{bondi2024} and the Hawaii eROSITA Ecliptic Pole Survey Catalog \citep[HEROES;][]{taylor2023}, which is derived from data from the Subaru Hyper Suprime-Cam \citep[HSC;][]{aihara2018}, and has an astrometric accuracy of the order of tens of mas. They also use a 1.5\arcsec~LOFAR image of the EDFN to improve the multi-wavelength identifications. We applied their filter to remove sources from HEROES that are likely associated with stars. We also only selected sources with a likelihood ratio larger than 0.0079, which they indicate as corresponding to reliable matches, and require from the radio source properties, similar to our high resolution source selection, that they are single component sources and have peak intensities at least 10 times the local RMS and at least half the total integrated flux density. We find within 0.6\arcsec~distance 1207 cross-matches with our LOFAR catalogue, where the astrometric offsets between LOFAR and their catalogue are $\Delta$RA=$-231.0\pm66.5$~mas and $\Delta$DEC=$-2.1\pm52.2$~mas, which is similar to what we found for the \Euclid Q1 sources.

After all corrections, we find median offsets of \mbox{$\Delta$RA$=-7.7\pm55.1$~mas}~and~\mbox{$\Delta$Dec$=1.4\pm60.0$~mas} relative to the \Euclid\ Q1 sources (right panel of Figure~\ref{fig:astrocorr}). Our astrometric frame is therefore aligned with that of \Euclid\ to well below the size of the restoring beam. The scatter on $\Delta$RA and $\Delta$DEC is an upper limit on the source positional uncertainty, as it also includes the positional uncertainties of the \Euclid\ sources and genuine offsets between the radio emission and the optical position of the host galaxy. For a point source in thermal noise, this uncertainty is set by the size of the restoring beam and the peak SNR of the source as $\sigma \approx \theta_{\rm beam}/(2\,{\rm SNR})$ \citep{condon1997}, corresponding for example to $\sim$35~mas at SNR~$=5$ for a beam of $\sim$0.35\arcsec. Residual calibration errors add to this, so the true per-source uncertainty lies between this theoretical value and the measured scatter.

\subsection{Polarisation}\label{sec:polcal}

LOFAR long-baseline observations approach the angular resolution of \Euclid, allowing polarised radio emission to be associated directly with host galaxies and their environments. Together with \Euclid photometric redshifts, this enables studies of cosmic magnetism as a function of redshift and environment. To allow for deep linear polarisation imaging, we corrected for polarisation leakage in the visibility data during the DI calibration on the DI calibrator 4C~+65.22 (see Appendix \ref{sec:dical}). However, linear polarisation angles have remaining residual offsets between observations due to ionospheric Faraday rotation \citep[e.g.][]{sotomayor2013, vanweeren2026}, which requires alignment in Faraday depth space using a known linearly polarised source \citep[e.g.][]{hales2017, piras2024, vanweeren2026}. 
We selected the source ILTJ175824.6+653537, which is the northern lobe of the FR\,II radio galaxy 7C~1758+6535 \citep[also 8C~1758+655, at $z=0.80$;][]{lacy1999} and is known to be linearly polarised at 144~MHz \citep{sullivan2023}.
It is also one of our calibrator sources, implying it has high SNR in Stokes I at 0.3\arcsec.

\begin{figure}[htbp]
 \centering
\includegraphics[width=1\linewidth]{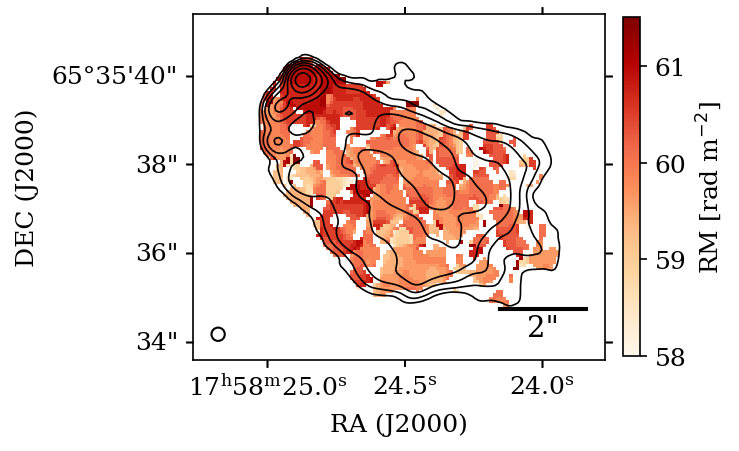}
  \caption{RM map of the polarisation alignment calibrator ILTJ175824.6+653537 with Stokes I contours with levels 20 $\times$ $\sigma_{\text{RMS}}$ $[1,2,4,8,16,32,...]$, where $\sigma_{\text{RMS}}$ = 15.9 $\upmu$Jy~beam$^{-1}$. The beam size is indicated in the bottom-left corner. The polarised intensity map with Stokes I contours is shown in Appendix \ref{app:polarisation}.}
\label{fig:polRM}
\end{figure}

\begin{table}
\centering
\caption{The rotation measure (RM) values and intrinsic polarisation angle ($\chi_{0}$) for each observation.}
\begin{tabular}{l c c} \toprule
    \textbf{Observ. ID} & RM (rad~m$^{-2}$) & \textbf{$\chi_{0}$} (rad) \\ \midrule
    L720380 & 60.79$ \pm 0.01$ & 0.68$\pm0.01$ \\
    L725456 & 60.79$ \pm 0.01$ & 0.82$\pm0.01$ \\
    L726710 & 60.77$ \pm 0.01$ & 0.87$\pm0.02$ \\
    L727112 & 60.76$ \pm 0.01$ & 0.64$\pm0.01$ \\
    L733079 & 60.82$ \pm 0.01$ & 1.10$\pm0.01$ \\
    L747615 & 60.87$ \pm 0.01$ & 0.15$\pm0.01$ \\
    L751368 & 60.82$ \pm 0.01$ & 0.91$\pm0.02$ \\
   \bottomrule
\end{tabular}
\label{table:rotmeas}
\end{table}

The polarisation angle ($\chi$) varies as a function of wavelength squared ($\lambda^2$) as $\chi(\lambda^{2}) = \chi_{0} + \mathrm{RM}\,\lambda^{2}$, for rotation measure RM. To align our observations, we measure the values of RM and $\chi_{0}$ and use a reference observation to align all observations to the same Faraday depth, following the method outlined by \cite{vanweeren2026}.
The RM and $\chi_{0}$ values for each observation are reported in Table \ref{table:rotmeas}. We chose L733079 as our reference observation, as it corresponds to an observation that had stable calibration solutions and was not affected by strong ionospheric effects. 

After the alignment, we use the \texttt{RM-Tools} package \citep{2020ascl.soft05003P,eck2026} to perform RM-synthesis \citep{brentjens2005} and RM-clean \citep{2009A&A...503..409H}, which deconvolves the discretely sampled Faraday dispersion function (FDF) to remove sidelobes using the rotation measure spread function.
Figure~\ref{fig:polRM} shows the deep RM map of the polarisation alignment calibrator, imaged with the multi-scale deconvolution in RM-space option in \texttt{WSClean} (Offringa et al. in prep.), overlaid with Stokes I contours. At the hotspot used for the alignment, we measure ${\rm RM}=60.82\pm0.01$~rad~m$^{-2}$, consistent with the value of $60.76\pm0.01$~rad~m$^{-2}$ reported by \citet{sullivan2023} if we include the typical residual ionospheric Faraday rotation correction errors up to $\sim$0.07~rad~m$^{-2}$ \citep{porayko2019, snidaric2023}. We find the RM value to decrease with increasing distance from the hotspot, which may be due to magnetised gas being compressed and draped around the advancing lobe \citep[e.g.][]{guidetti2011}.

To demonstrate that linearly polarised emission can also be detected from other sources in the field, we imaged additional sources in our FoV that are included in the LOFAR RM grid of \citet{sullivan2023}, which was generated from the LOFAR Two Metre Sky Survey \citep[LoTSS;][]{shimwell2017,shimwell2019,shimwell2022,shimwell2026} images at 20\arcsec\ resolution. For ILTJ174640.23+662528.6, we measure an RM of $57.00\pm0.01$\,rad\,m$^{-2}$ and a polarisation fraction of 26.3\%. For ILTJ175834.71+655253.9, we measure an RM of $41.40\pm0.05$\,rad\,m$^{-2}$ and a polarisation fraction of 42.9\%. Both polarisation fractions are corrected for Ricean bias \citep{wardle1974}. Their Stokes~I images with polarised intensity contours are shown in Appendix~\ref{app:polarisation}. Both RMs are consistent with the LOFAR RM grid, but the polarisation fractions are a factor of $\sim$3 and $\sim$27 higher, respectively, than those reported by \citet{sullivan2023}. We attribute this to the fact that at 1.2\arcsec\ resolution ILTJ174640.23+662528.6 is partly resolved with diffuse emission surrounding the compact component that is resolved out at 0.3\arcsec, while ILTJ175834.71+655253.9 is a completely resolved diffuse lobe. In both sources, the polarised emission is confined to small regions. This means that at 20\arcsec\ resolution, where both sources are unresolved, the compact polarised regions are averaged within a single beam with surrounding emission. The larger beam will increase the peak intensity for Stokes I without adding polarised flux if the beam is mixed with unpolarised emission, while weaker emission with different polarisation angles may also partially cancel the polarised signal through beam depolarisation \citep[e.g.][]{sokoloff1998,haverkorn2004,sullivan2018}. Both effects lower the polarisation fraction measured at 20\arcsec\ relative to that measured at 0.3\arcsec.

Two other compact sources from the RM grid of \citet{sullivan2023}, which have polarisation fractions below 0.1\% in their catalogue, are dominated by instrumental leakage in our images. These sources are the DD calibrators of facets 3 and 4 and are located 1.5 and 1.4\,deg from the leakage calibrator, respectively. They show leakages of 0.76\% and 0.54\%, compared with 0.29\% for the leakage calibrator itself. This increase in leakage with angular distance is due to residual DD effects, as the leakage correction is derived in the direction of the leakage calibrator and does not fully apply elsewhere in the field. A more detailed investigation of the instrumental leakage across the field, together with a systematic search for additional polarised sources, will be presented in a forthcoming paper.

\section{Future data releases}\label{sec:future}

\begin{figure}[htbp]
 \centering
\includegraphics[width=0.95\linewidth]{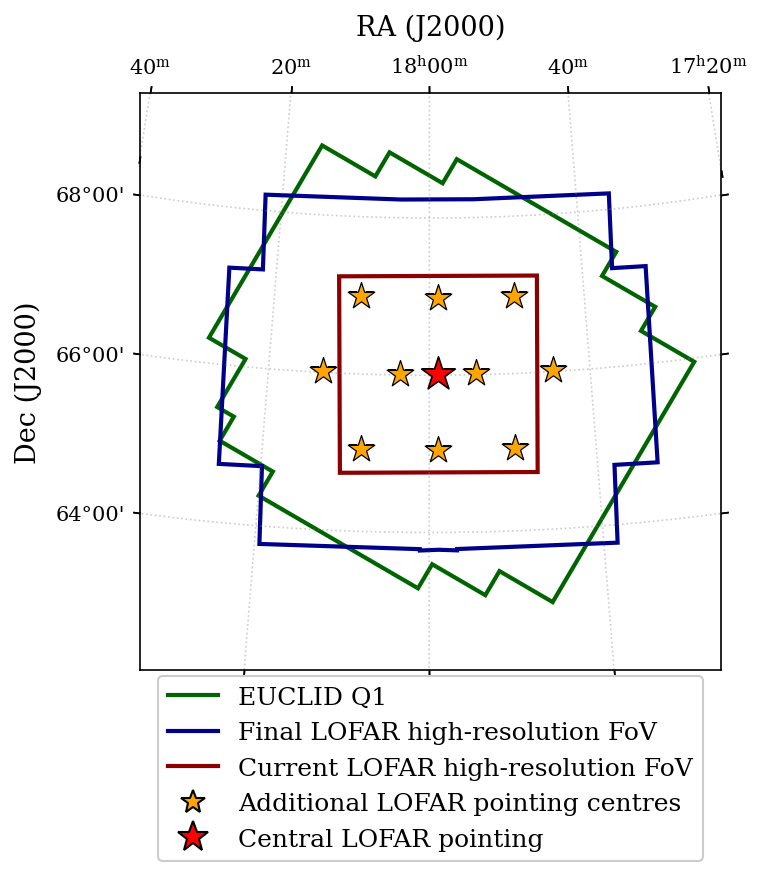}
  \caption{Sky coverage of the current and future LOFAR high-resolution observations of the EDFN. The green outline shows the footprint of the \Euclid Q1 data release. The dark red box marks the 6.3~deg$^{2}$ FoV of the current LOFAR high-resolution image. The orange stars mark the 10 additional LOFAR pointing centres of the flanking observations. The blue outline shows the high-resolution FoV after combining the 6.3~deg$^2$ FoVs from all ten pointings.}
\label{fig:region_footprint}
\end{figure}

The deep wide-field image presented in this work is part of a series of data releases of deep LOFAR images from the EDFN. We processed data from the \texttt{LC12\_027} project. A further 264~hours on the EDFN in the LOFAR archive, from the \texttt{LT16\_005} (PI: P.~Best) project, consist of observations with dithered pointing centres offset up to 1.5~deg from the FoV centre considered here. Combining them will bring the total mosaicked area to approximately 20~deg$^2$ and will increase the depth of the central region. This mosaic will cover most of the \Euclid Q1 EDFN area, as shown in Figure \ref{fig:region_footprint}. These LOFAR observations were taken more recently and closer to solar maximum, and their data quality is likely poorer than that of the data presented here \citep[][see Appendix A]{botteon2026}. How well they can be calibrated (if at all) will depend on the data quality and on future improvements to \texttt{PILOT}.

Looking further ahead, the LOFAR2.0 Ultra Deep Observation (LUDO)\footnote{\url{https://sites.google.com/view/lofarultradeep/home}} is planned to push LOFAR imaging of the EDFN to even higher sensitivities by combining 3200~hours of data to reach a target area-weighted average sensitivity of 2~$\upmu$Jy~beam$^{-1}$ across the central 3.7~deg$^2$. With its 0.3\arcsec~resolution, this will become the deepest radio image below 200~MHz, as both LOFAR's Dutch-only imaging \citep[e.g.][]{sabater2021, shimwell2025} and the future SKA-Low \citep{dewdney2009} are confusion-limited, unless SKA-Low's baselines are extended \citep{timmerman2026}.

\section{Conclusions}\label{sec:conclusions}

We release deep 6.3~deg$^{2}$ sub-arcsecond LOFAR images and a multi-resolution catalogue of the EDFN with 37\,791 unique sources, based on 56~hours of observations in the 120--168~MHz band. These images and catalogue can be directly used alongside new upcoming deep \Euclid\ data releases. At 0.3\arcsec\ resolution, our radio image reaches a central RMS noise of 10.9~$\upmu$Jy~beam$^{-1}$, comparable in point source sensitivity to confusion-limited imaging with 500~hours of Dutch-only 6\arcsec\ LOFAR data. 

After astrometric corrections, our astrometric frame is aligned with that of \Euclid\ Q1 to \textasciitilde10~mas, with median offsets of $\Delta$RA=$-7.7\pm55.1$~mas and $\Delta$DEC=$1.4\pm60.0$~mas. This high astrometric precision makes the catalogue directly usable for cross-matching with current and upcoming \Euclid data releases, providing accurate host identifications for compact radio sources and enabling joint radio--optical/near-infrared morphological studies of AGN and star-forming galaxies on small angular scales. 

The EDFN offers a unique opportunity to combine deep low-frequency polarimetry with deep optical and near-infrared imaging. To align polarisation angles across our combined observations, we used a known linearly polarised radio lobe. We measure an instrumental leakage of 0.29\% at the position of the leakage calibrator, increasing to 0.76\% at 1.5\,deg owing to residual DD effects. We also recover RMs for three sources consistent with the 20\arcsec~LOFAR RM grid but find higher polarisation fractions at 0.3\arcsec, demonstrating the benefit of sub-arcsecond resolution linear polarisation imaging.

This is the first paper on sub-arcsecond resolution LOFAR data for the EDFN field. The next will extend the area to approximately 20~deg$^{2}$. Later, during the LOFAR2.0-era, LUDO aims to increase the depth to an area-weighted average sensitivity of 2~$\upmu$Jy~beam$^{-1}$ across the central 3.7~deg$^2$.

\section*{Data availability}

The images and catalogues produced in this work have been deposited, with data provenance, in the SURF Data Repository (SDR) and can be accessed without restrictions or registration at \url{https://repository.surf.nl/records/fzavf-sdv95}. The SDR guarantees a retention period of at least 5 years, after which the retention period will be extended or the data will be moved to another public repository. The catalogues and images will also be made available through the ASTRON Virtual Observatory service (\url{https://vo.astron.nl}), together with a description of all catalogue columns.
All products are enriched with additional metadata to improve reproducibility. These efforts are part of the OSCARS project \citep{oscars, dejong_fair}.

\begin{acknowledgement}
The authors acknowledge the OSCARS project, which has received funding from the European Commission’s Horizon Europe Research and Innovation programme under grant agreement No. 101129751.
SV acknowledges support from NWO through The Dark Universe Science Collaboration (DUSC): Cosmology with the \Euclid mission (OCENW.XL21.XL21.025; Grant ID: \url{https://doi.org/10.61686/NHOQI85483})
This publication is part of the project CORTEX with file number NWA.1160.18.316 of the research programme NWA-ORC which is (partly) financed by the Dutch Research Council (NWO) under the grant \url{https://doi.org/10.61686/CJLAY91420}. This work is co-funded by the EGI-ACE project (Horizon 2020) under Grant number 101017567.
This publication is part of the project \textit{Deep high-resolution LOFAR imaging} with file number 2023.040 of the research programme Computing Time on National Computing Facilities which is (partly) financed by the Dutch Research Council (NWO).
This publication is part of the project \textit{Uncovering the wide high-resolution sky with LOFAR} with file number \textit{2025.043} of the research programme \textit{Computing Time on National Computer Facilities} which is (partly) financed by the Dutch Research Council (NWO) under the grant \url{ https://doi.org/10.61686/JACQA20438}.
LKM is grateful for support from a UKRI FLF [MR/Y020405/1] and LOFAR-UK via STFC [ST/V002406/1]. 
DVL acknowledges support from the Department of Atomic Energy, under project, ``Next Generation Instrumentation for Radio Astronomy'' and the project UID number is RTI4017.
This publication is part of the project Probing the Formation of Galaxy Clusters and their Progenitors with High-Resolution Radio Imaging with file number VI.C.252.058 of the NWO Talent Programme which is (partly) financed by the Dutch Research Council (NWO) under the grant \url{https://doi.org/10.61686/AZVOB10686}.

The public release of the data associated with this work was made possible by funding from the Astrophysics Centre for Multi-messenger studies (ACME) project. ACME project has received funding from the European Union's Horizon Europe Research and Innovation programme under Grant Agreement No 101131928.

 LOFAR data products were provided by the LOFAR Surveys Key Science project (LSKSP; \url{https://lofar-surveys.org/}) and were derived from observations with the International LOFAR Telescope (ILT). LOFAR \citep{haarlem2013} is the Low Frequency Array, designed and constructed by ASTRON. It has observing, data processing, and data storage facilities in several countries, which are owned by various parties (each with their own funding sources), and which are collectively operated by the LOFAR ERIC under a joint scientific policy. The efforts of the LSKSP have benefited from funding from the European Research Council, NOVA, NWO, CNRS-INSU, the SURF Co-operative, the UK Science and Technology Funding Council and the Jülich Supercomputing Centre.

This work made use of Flocs (\url{https://github.com/FLOCSoft}) for (part of) its data reduction.

\end{acknowledgement}

\bibliographystyle{bst}
\bibliography{bib}

\appendix

\section{Calibration}\label{sec:calibration}

\subsection{Direction-independent calibration}\label{sec:dical}

The DI calibration step is the first stage of the data processing in which we derive calibration solutions for the international stations using a source within the target field. For this step we use the \texttt{delay-calibration.cwl} workflow from \texttt{PILOT}. This step applies the DI solutions that are obtained by the \texttt{DDF}-pipeline. Sources outside of the 6.3~deg$^{2}$ FoV are subtracted, using the 6\arcsec~model and calibration solutions from the \texttt{DDF}-pipeline, after which a single high SNR source is selected from the Long-Baseline Calibrator Survey \citep[LBCS; e.g.][]{jackson2016,jackson2022} within the FoV. It phase-shifts to this source, applies a primary beam correction in its direction, and averages down to a data resolution of 32~sec and 390.72~kHz to ``smear out'' signal from other sources in the field. Although this is all fully automated in the workflow, we know from \cite{dejong2024a} that providing the final DI calibration with an accurate sky model and additional tuning of calibration parameters, may further improve the final calibration solutions.\footnote{The automated default calibration with \texttt{PILOT} did not yet include leakage calibration at the time of processing. This is essential for polarimetry (see Section \ref{sec:polcal}).}

With the LBCS catalogue we found the radio galaxy identified as 4C~+65.22 or 8C~1747+655 \citep[$\text{RA}= 17^\mathrm{h}47^\mathrm{m}13.89^\mathrm{s}$, $\text{Dec} = +65^\circ32'35.8''$ in J2000; e.g.][]{lacy1993, kollgaard1995, brinkmann1999}, which is associated with an overdensity of radio galaxies at redshift of $z=1.52$ \citep{koyama2014}, to be a good source for DI calibration. This source has a flux density of 2.8~Jy \citep{bondi2024}. Although it lies 1.28\degree{} from the pointing centre of our observations, it has the highest SNR in the FoV, making it a suitable DI calibrator. We also verified that it is unpolarised at 144~MHz, using the LOFAR RM-grid catalogue \citep{sullivan2023}.

\begin{figure}[htbp]
 \centering
\includegraphics[width=0.8\linewidth]{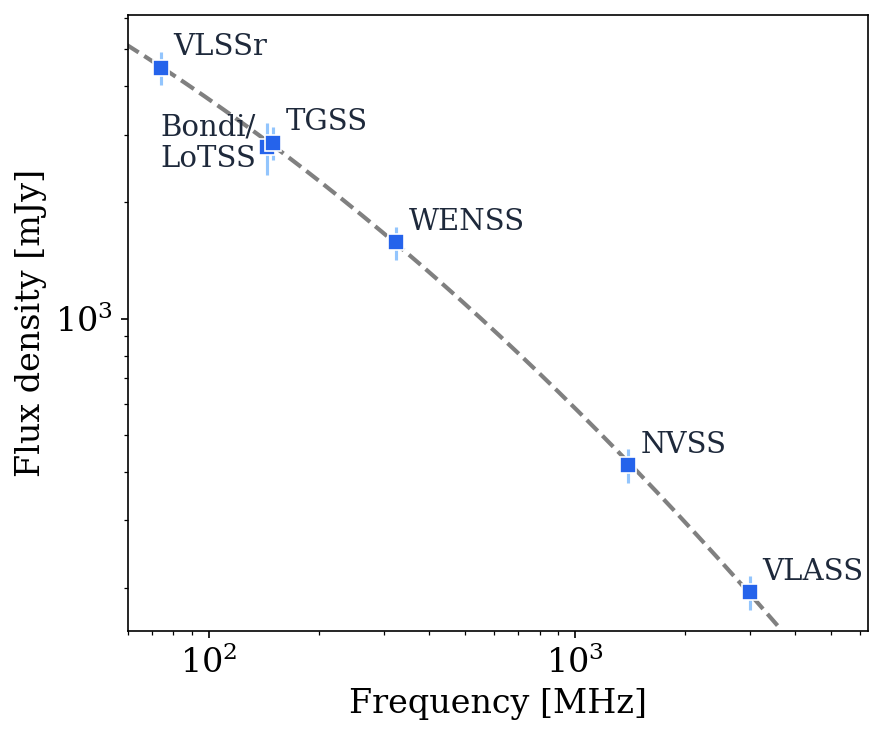}
  \caption{Fitted spectra across various surveys, including the Very Large Array (VLA) Low-frequency Sky Survey (VLSS) at 74~MHz \citep[VLSSr;][]{lane2014}, the LoTSS at 144~MHz \citep{shimwell2017,shimwell2019,shimwell2022,shimwell2026}, the TIFR GMRT Sky Survey at 150~MHz \citep[TGSS;][]{intema2017}, the Westerbork Northern Sky Survey at 325~MHz \citep[WENSS;][]{rengelink1997}, the NRAO VLA Sky Survey at 1.4~GHz \citep[NVSS;][]{condon1998}, and the Very Large Array Sky Survey at 3~GHz \citep[VLASS;][]{lacy2020}. We also added \cite{bondi2024} as a reference to the 6\arcsec~EDFN observations, although they overlap with LoTSS. The line is fitted by $\log_{10}{(S)}=-0.14\log_{10}^{2}{(\nu)}-0.10\log_{10}{(\nu)}+4.33$, where $S$ is the measured integrated flux density in mJy and $\nu$ the frequency in MHz.}
\label{fig:spectrum}
\end{figure}

\begin{figure*}[htbp]
 \centering
\includegraphics[width=0.8\linewidth]{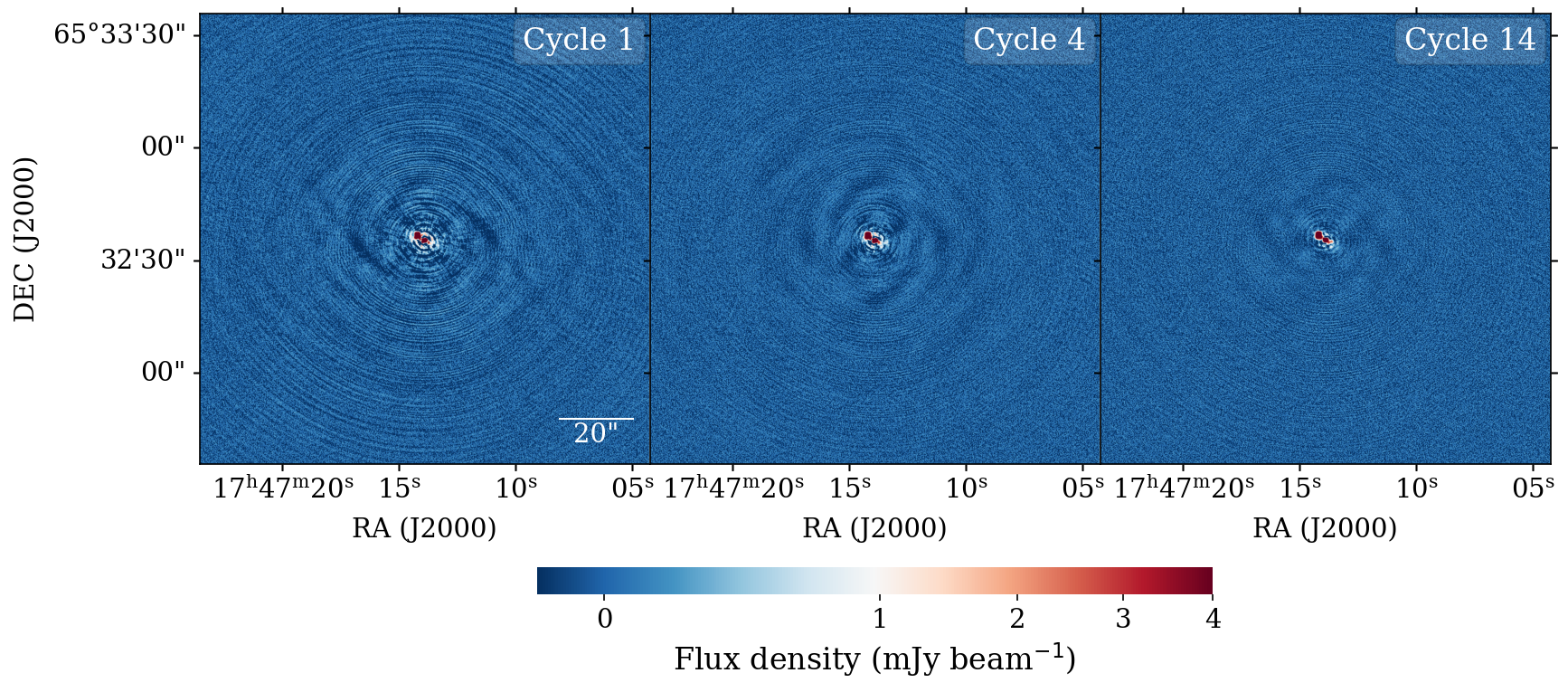}
  \caption{Calibration progress over self-calibration cycle 1, 4, and 14 for the DI calibrator. These Stokes I images are the self-calibration images for the observation with ID L720380.}
\label{fig:diselfcal}
\end{figure*}

\begin{figure*}[htbp]
 \centering
\includegraphics[width=0.85\linewidth]{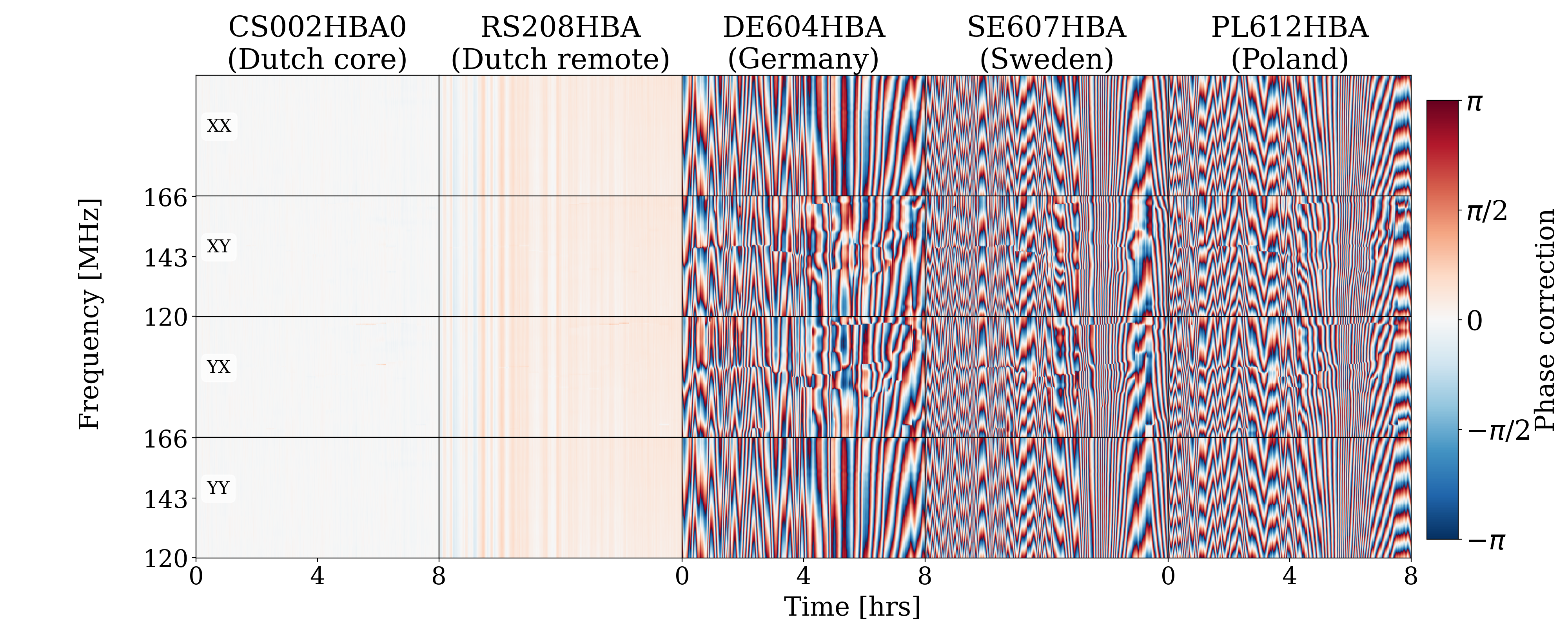}
\includegraphics[width=0.85\linewidth]{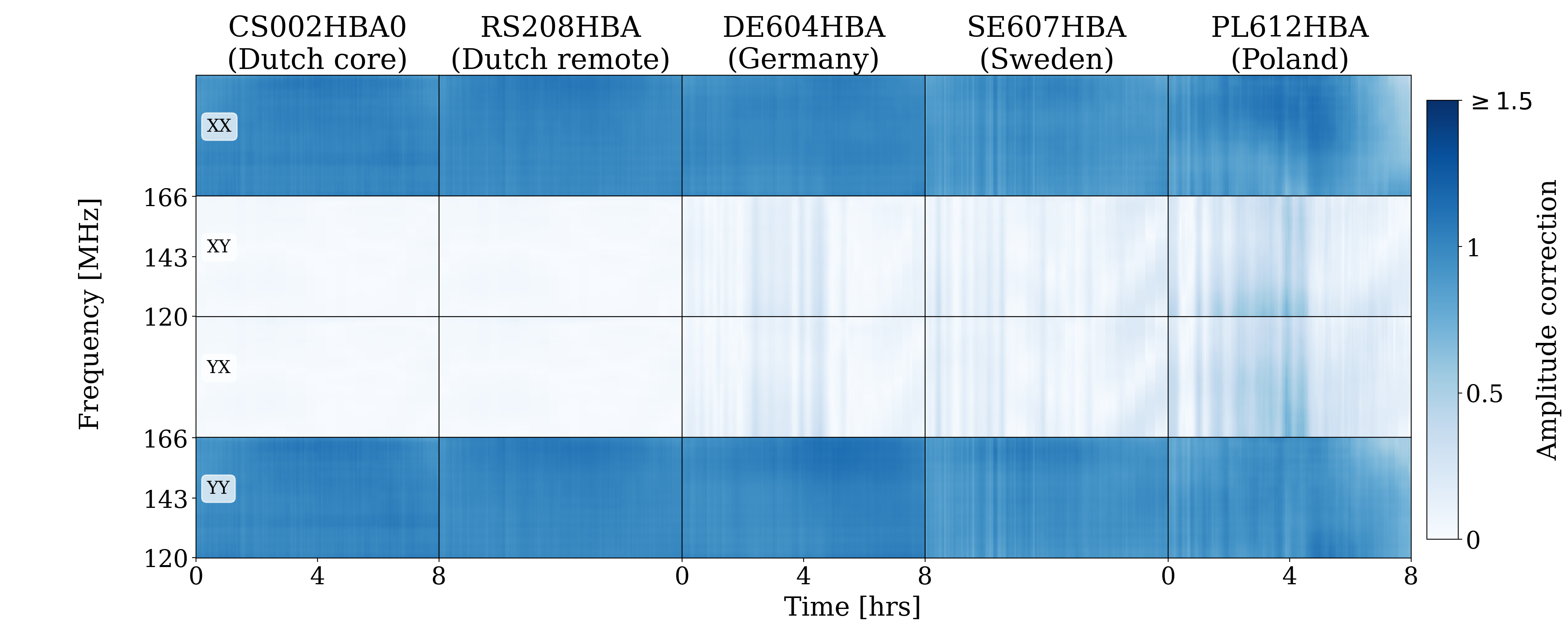}
  \caption{Calibration solutions corresponding to the last self-calibration cycle of the observation with ID L720380. The top panel shows the phase calibration solutions, while the lower panel shows the amplitude calibration solutions.}
\label{fig:diselfcalsol}
\end{figure*}

Since we found that the DI calibrator source is resolved at 0.3\arcsec~into two main components, the spectral index of the different source components could vary across the source. This implies that we cannot follow the strategy from \cite{dejong2024a}, where they use an accurate point source  sky model, by encoding all information in a single text file with \texttt{PyBDSF} \citep{mohan2015} and enforcing the calibration to follow this model without self-calibration. Instead, we generated a set of 12 sky model images, split into frequency channels, so that we can capture the in-band spectrum across the source in 12 channels. Since these sky model images need to cover the full frequency bandwidth from all observations, we chose observation L751368 (see Table \ref{table:metadata}) as our reference observation. By running 60 self-calibration cycles, starting with a 2.8~Jy point source model, while experimenting with the automated \texttt{PILOT} parameters to find the best-resulting images and calibration solutions, we obtained our best sky model images. These images were forced to fit a global sky model, obtained by fitting a curve through flux densities from external surveys (see Figure \ref{fig:spectrum}) and scaling the total flux in each of the sky model images to follow this fit. As a result, the flux density varies from 3.3 to 2.6~Jy across the full 120–168~MHz bandwidth. With this sky model, we further fine-tuned our calibration strategy and converged to the following calibration steps as outlined below. This calibration strategy follows a similar approach to \cite{dejong2024a}, with adjustments to the various parameters and additional calibration steps. We refer to Table 3 in their paper for the description of the various calibration operation names.
\begin{enumerate}[label=\textbf{\arabic*.}, font=\sffamily]
    \item \textbf{\texttt{scalarphasediff}}: Since our calibrator is unpolarised, we first correct for differential Faraday rotation, once the data has been converted from a linear to a circular polarisation basis. Following \cite{dejong2024a}, we require the Dutch stations to share identical solutions in this step, since differential Faraday rotation has a negligible effect on shorter baselines. A solution interval of 4~min proved suitable, with the frequency axis constrained using a 15~MHz smoothness kernel.
    \item \textbf{\texttt{scalarphase I}}: We proceed by deriving polarisation-independent phase corrections. This first iteration targets `fast' phase variations on the international stations, using a 32~sec solution interval together with a tight 1.5~MHz frequency smoothness kernel. As in \cite{dejong2024a}, the phase solutions for the Dutch core and remote stations are afterwards reset to 0 and amplitudes to 1, so that only the international station calibration solutions are retained. This step has the combination of short solution interval and small frequency constraints during the calibration process, which reflects the larger phase variability expected on the longest baselines.
    \item \textbf{\texttt{scalarphase II}}: The first phase corrections are followed by a second iteration of polarisation-independent phase corrections that targets `fast' phase changes with a 32~sec solution interval, but this time the Dutch remote stations are included in the solve, with only the Dutch core stations reset (phases to 0, amplitudes to 1) afterwards. Here, a larger frequency smoothness kernel of 10~MHz was found to result in more stable solutions for the Dutch stations.
    \item \textbf{\texttt{scalarcomplexgain} I}: Having addressed the phase errors, we apply from the 3rd self-calibration cycle also polarisation-independent phase and amplitude calibration using a 15~min solution interval, constraining the frequency axis with a 10~MHz smoothness kernel.
    \item \textbf{\texttt{scalarcomplexgain} II}: A second round of polarisation-indepenent phase and amplitude calibration follows in the 3rd self-calibration cycle, using shorter 4~min solution intervals but a considerably larger frequency smoothness kernel of 30~MHz. This targets faster temporal variations, at the cost of reduced degrees of freedom from the broader frequency smoothing.
    \item \textbf{\texttt{scalarcomplexgain} III}: A third polarisation-indepenent phase and amplitude calibration step reverses this trade-off between degrees of freedom and calibration parameters in the 3rd self-calibration cycle, adopting long 2~hour solution intervals alongside a much narrower 2~MHz frequency smoothness kernel, allowing it to capture faster variations across frequency.
    \item \textbf{\texttt{fulljones}}: From the 5th self-calibration cycle a full-Jones calibration step is added as well. This corrects phase and amplitude leakage in the RL and LR cross-hands. Because the full-Jones DI corrections for the Dutch stations were carried over from the \texttt{DDF}-pipeline, their leakage corrections are now constrained to be the same. This step uses a 20~min solution interval with a 5~MHz frequency smoothness kernel.
\end{enumerate}
This process was carried out over 14 self-calibration cycles, with the \texttt{uvmin} parameter set to 40\,000$\lambda$, which guards against artefacts arising from an incomplete sky model. The calibration solutions from the last self-calibration cycle were then combined into a single full-Jones solution file, which was applied to the full-resolution data (1~sec and 12.21~kHz). 
We calibrated all observations individually during this step, after which we combined them during the DD-calibration (see Appendix \ref{sec:ddcal}) to ensure they are astrometrically aligned.

We visually confirmed that the calibration images showed significant improvement across self-calibration cycles, in terms of both residual artefacts and RMS noise levels (see Figure \ref{fig:diselfcal}). We also verified that the phase calibration solutions were relatively smooth without unexpected features and that the amplitude solutions are not noisy (see Figure \ref{fig:diselfcalsol}).

\subsection{Direction-dependent calibration}\label{sec:ddcal}

After DI calibration, we apply the DD calibration strategy discussed in \cite{dejong2025b}. This implies that we first derive DD calibration solutions for the Dutch LOFAR stations with the joint-solve option from \texttt{facetselfcal} \citep{vanweeren2021}, before calibrating the international stations.
We make use of the new antenna grouping functionalities in \texttt{DP3} \citep{dp3}, which allows the frequency smoothness constraints and solution intervals to be different for different station groups. We use this to derive phase corrections for the Dutch core stations with larger solution intervals or larger frequency smoothness kernels than the Dutch remote stations, as we expect the phase variations to be smaller for shorter baselines.
With this option we updated the self-calibration strategy from \citet{dejong2025b} by splitting it into three steps with adjusted solution intervals and frequency smoothness kernels, as outlined below. These steps distinguish between low and high SNR regimes, which is based on visual inspection and manual adjustment rather than on a fixed SNR threshold. 
\begin{enumerate}[label=\textbf{\arabic*.}, font=\sffamily]
\item \textbf{\texttt{scalarphase I}}: A first polarisation-independent phase calibration step corrects for fast time-dependent variations, using 16~sec solution intervals with a 10~MHz frequency smoothness kernel for the Dutch remote stations, and 64~sec solution intervals with a 20~MHz kernel for the Dutch core stations.
\item \textbf{\texttt{scalarcomplexgain}}: Following the phase calibration, we apply a combined polarisation-independent phase and amplitude calibration step, using solution intervals ranging from 20 to 80~min and frequency smoothing kernels ranging from 5 to 40~MHz. The choice of these values depends on the SNR of the given direction.
\item \textbf{\texttt{scalarphase II}}: A second polarisation-independent phase calibration step is used to correct for slower phase variations. We use a fixed solution interval of 5~min for all Dutch stations, with frequency smoothing kernels of either 20 or 30~MHz. The choice of frequency smoothing kernel depends on the SNR of the given direction and on manual adjustments, with brighter directions generally assigned smaller smoothing kernels. The Dutch core stations are constrained to have the same solutions.
\end{enumerate}
Through manual inspections we find an optimal layout for this step using 33 directions.

The direction-dependent corrections obtained after 6 self-calibration cycles were passed to the \texttt{dd-calibration.cwl} workflow of \texttt{PILOT}, which calibrates the international LOFAR stations while holding most of the Dutch-station corrections fixed to retain the calibration solutions from the previous Dutch-only DD calibration step. The workflow follows the strategy from \citet{dejong2025b} and relies on the so-called phasediff-score \citep{dejong2024a}, which is an SNR metric that quantifies the noisiness of the calibration solutions for a given solution interval and frequency smoothness constraint during \texttt{scalarphasediff} calibration (see first calibration operation in Section \ref{sec:dical}). With this score the workflow identifies the directions that are suitable for self-calibration on high-SNR target sources and sets the corresponding \texttt{facetselfcal} parameters automatically. It also decides, for each calibrator individually, whether its SNR is sufficient to allow the Dutch remote-station corrections to be refined further during the final calibration step involving all LOFAR stations.

We started with all directions with peak intensities above 25~mJy~beam$^{-1}$ from \citet{bondi2024} as input to this automated selection, from which \texttt{PILOT} selected 41. All self-calibration images were inspected automatically with the AI model from \citet{dejong2025b}, which has recently been retrained on new unseen image data from other high-resolution LOFAR observations \citep[][Timmerman et al. subm.]{escott2026}. The automated inspection also included the use of the default validation metrics implemented in \texttt{PILOT}.

\section{Facet resolution and noise levels}\label{sec:facetinformation}

\begin{table*}
\caption{Resolutions and RMS noises of each individual facet.}
\centering
\begin{tabular}{|c| c c | c c | c c |}
\arrayrulecolor{gray}\toprule
 & \multicolumn{2}{c}{{\large\textbf{0.3\arcsec}}} 
 & \multicolumn{2}{c}{{\large\textbf{0.6\arcsec}}} 
 & \multicolumn{2}{c}{{\large\textbf{1.2\arcsec}}} \\ \midrule
{\small \textcolor{darkgray}{\textbf{Facet}}} 
& {\small \textcolor{darkgray}{\textbf{Resolution}}} 
& {\small \textcolor{darkgray}{\textbf{RMS}}} 
& {\small \textcolor{darkgray}{\textbf{Resolution}}} 
& {\small \textcolor{darkgray}{\textbf{RMS}}} 
& {\small \textcolor{darkgray}{\textbf{Resolution}}} 
& {\small \textcolor{darkgray}{\textbf{RMS}}} \\
& {\small (arcsec $\times$ arcsec)} 
& {\small ($\upmu$Jy~beam$^{-1}$)} 
& {\small (arcsec $\times$ arcsec)} 
& {\small ($\upmu$Jy~beam$^{-1}$)} 
& {\small (arcsec $\times$ arcsec)} 
& {\small ($\upmu$Jy~beam$^{-1}$)} \\ [0.15cm] \midrule
\textbf{0} & 0.36 $\times$ 0.43 & 17.7 & 0.61 $\times$ 0.64 & 24.3 & 1.05 $\times$ 1.92 & 39.0 \\
\textbf{1} & 0.36 $\times$ 0.44 & 19.3 & 0.63 $\times$ 0.66 & 24.6 & 1.14 $\times$ 2.45 & 36.4 \\
\textbf{2} & 0.35 $\times$ 0.42 & 16.5 & 0.59 $\times$ 0.63 & 22.3 & 1.03 $\times$ 1.68 & 35.7 \\
\textbf{3} & 0.40 $\times$ 0.48 & 28.0 & 0.70 $\times$ 0.79 & 38.9 & 1.62 $\times$ 2.98 & 48.4 \\
\textbf{4} & 0.38 $\times$ 0.45 & 21.2 & 0.67 $\times$ 0.68 & 29.6 & 1.18 $\times$ 2.54 & 39.5 \\
\textbf{5} & 0.36 $\times$ 0.43 & 18.1 & 0.62 $\times$ 0.65 & 24.5 & 1.06 $\times$ 2.06 & 36.8 \\
\textbf{6} & 0.37 $\times$ 0.44 & 18.9 & 0.64 $\times$ 0.66 & 25.1 & 1.12 $\times$ 2.36 & 35.1 \\
\textbf{7} & 0.34 $\times$ 0.41 & 13.3 & 0.57 $\times$ 0.61 & 18.7 & 1.02 $\times$ 1.60 & 29.7 \\
\textbf{8} & 0.37 $\times$ 0.45 & 20.9 & 0.67 $\times$ 0.68 & 28.0 & 1.28 $\times$ 2.72 & 39.1 \\
\textbf{9} & 0.37 $\times$ 0.45 & 19.9 & 0.68 $\times$ 0.69 & 27.4 & 1.37 $\times$ 2.79 & 40.0 \\
\textbf{10} & 0.34 $\times$ 0.41 & 14.3 & 0.57 $\times$ 0.62 & 19.2 & 1.02 $\times$ 1.59 & 30.7 \\
\textbf{11} & 0.35 $\times$ 0.42 & 15.0 & 0.59 $\times$ 0.63 & 21.1 & 1.04 $\times$ 1.79 & 32.2 \\
\textbf{12} & 0.36 $\times$ 0.43 & 18.3 & 0.62 $\times$ 0.65 & 24.3 & 1.11 $\times$ 2.28 & 35.7 \\
\textbf{13} & 0.34 $\times$ 0.41 & 14.0 & 0.57 $\times$ 0.61 & 19.1 & 1.02 $\times$ 1.57 & 31.1 \\
\textbf{14} & 0.34 $\times$ 0.41 & 13.7 & 0.58 $\times$ 0.62 & 18.7 & 1.03 $\times$ 1.68 & 29.2 \\
\textbf{15} & 0.33 $\times$ 0.39 & 10.9 & 0.55 $\times$ 0.59 & 15.4 & 0.99 $\times$ 1.33 & 26.1 \\
\textbf{16} & 0.34 $\times$ 0.40 & 13.2 & 0.56 $\times$ 0.60 & 17.5 & 1.01 $\times$ 1.46 & 27.4 \\
\textbf{17} & 0.35 $\times$ 0.41 & 13.9 & 0.58 $\times$ 0.62 & 19.3 & 1.04 $\times$ 1.74 & 29.3 \\
\textbf{18} & 0.34 $\times$ 0.40 & 12.5 & 0.56 $\times$ 0.60 & 17.7 & 1.01 $\times$ 1.48 & 29.9 \\
\textbf{19} & 0.35 $\times$ 0.42 & 19.8 & 0.59 $\times$ 0.63 & 26.1 & 1.04 $\times$ 1.76 & 40.3 \\
\textbf{20} & 0.34 $\times$ 0.41 & 13.0 & 0.57 $\times$ 0.62 & 17.9 & 1.04 $\times$ 1.69 & 29.3 \\
\textbf{21} & 0.35 $\times$ 0.41 & 14.5 & 0.58 $\times$ 0.62 & 19.0 & 1.04 $\times$ 1.72 & 31.2 \\
\textbf{22} & 0.36 $\times$ 0.43 & 17.5 & 0.61 $\times$ 0.64 & 23.3 & 1.08 $\times$ 2.18 & 33.3 \\
\textbf{23} & 0.34 $\times$ 0.40 & 12.2 & 0.56 $\times$ 0.60 & 17.2 & 1.01 $\times$ 1.48 & 29.0 \\
\textbf{24} & 0.33 $\times$ 0.41 & 13.1 & 0.57 $\times$ 0.61 & 18.3 & 1.03 $\times$ 1.64 & 29.6 \\
\textbf{25} & 0.34 $\times$ 0.40 & 13.1 & 0.56 $\times$ 0.60 & 18.4 & 1.01 $\times$ 1.45 & 28.5 \\
\textbf{26} & 0.33 $\times$ 0.39 & 11.8 & 0.56 $\times$ 0.59 & 16.8 & 1.00 $\times$ 1.37 & 27.6 \\
\textbf{27} & 0.34 $\times$ 0.41 & 13.0 & 0.57 $\times$ 0.61 & 18.8 & 1.02 $\times$ 1.61 & 29.6 \\
\textbf{28} & 0.34 $\times$ 0.40 & 13.0 & 0.57 $\times$ 0.61 & 17.8 & 1.02 $\times$ 1.53 & 28.9 \\
\textbf{29} & 0.36 $\times$ 0.43 & 17.1 & 0.61 $\times$ 0.64 & 22.4 & 1.09 $\times$ 2.14 & 35.1 \\
\textbf{30} & 0.33 $\times$ 0.39 & 12.0 & 0.56 $\times$ 0.60 & 17.0 & 1.00 $\times$ 1.43 & 27.7 \\
\textbf{31} & 0.36 $\times$ 0.43 & 18.4 & 0.62 $\times$ 0.65 & 24.5 & 1.09 $\times$ 2.16 & 35.9 \\
\textbf{32} & 0.34 $\times$ 0.41 & 13.1 & 0.57 $\times$ 0.61 & 18.0 & 1.02 $\times$ 1.55 & 28.2 \\
\textbf{33} & 0.35 $\times$ 0.41 & 13.5 & 0.57 $\times$ 0.62 & 18.2 & 1.02 $\times$ 1.61 & 28.2 \\
\textbf{34} & 0.35 $\times$ 0.42 & 15.1 & 0.58 $\times$ 0.63 & 20.1 & 1.03 $\times$ 1.70 & 31.3 \\
\textbf{35} & 0.35 $\times$ 0.43 & 17.0 & 0.60 $\times$ 0.64 & 23.8 & 1.05 $\times$ 1.91 & 36.9 \\
\textbf{36} & 0.37 $\times$ 0.44 & 20.3 & 0.66 $\times$ 0.68 & 27.5 & 1.26 $\times$ 2.61 & 40.4 \\
\textbf{37} & 0.35 $\times$ 0.42 & 17.4 & 0.59 $\times$ 0.64 & 23.9 & 1.05 $\times$ 1.89 & 37.9 \\
\textbf{38} & 0.35 $\times$ 0.43 & 17.7 & 0.61 $\times$ 0.65 & 23.7 & 1.09 $\times$ 2.20 & 35.9 \\
\textbf{39} & 0.36 $\times$ 0.45 & 24.4 & 0.68 $\times$ 0.68 & 34.4 & 1.26 $\times$ 2.69 & 53.1 \\
\textbf{40} & 0.37 $\times$ 0.45 & 20.2 & 0.64 $\times$ 0.67 & 27.0 & 1.13 $\times$ 2.37 & 38.2 \\
\bottomrule
\end{tabular}
\tablefoot{Facet numbers correspond to the numbers shown in Figure~\ref{fig:facetlayout}. The RMS is determined from the primary beam corrected residual image, using iterative $3\sigma$ clipping about the median.}
\label{table:facetinformation}
\end{table*}

Table~\ref{table:facetinformation} lists the restoring beam and RMS noise of each of the 41 facets (see Figure~\ref{fig:facetlayout}) for the 0.3\arcsec, 0.6\arcsec, and 1.2\arcsec\ images. The restoring beams are those fitted by \texttt{WSClean} for each facet image at its native resolution, and the RMS noise is measured with the standard deviation of the primary-beam corrected residual image.
The best resolution and sensitivity are reached in the central facet~15, with 0.33\arcsec$\times$0.39\arcsec\ and 10.9~$\upmu$Jy~beam$^{-1}$ at 0.3\arcsec, 0.55\arcsec$\times$0.59\arcsec\ and 15.4~$\upmu$Jy~beam$^{-1}$ at 0.6\arcsec, and 0.99\arcsec$\times$1.33\arcsec\ and 26.1~$\upmu$Jy~beam$^{-1}$ at 1.2\arcsec. Towards the edge of the field, both the restoring beam and the RMS noise increase, as the narrower primary beams of the international LOFAR stations reduce the effective weight of the longest baselines. Facet~3 has the largest restoring beam at all three resolutions (0.40\arcsec$\times$0.48\arcsec, 0.70\arcsec$\times$0.79\arcsec, and 1.62\arcsec$\times$2.98\arcsec), as well as the highest RMS noise at 0.3\arcsec\ and 0.6\arcsec\ (28.0 and 38.9~$\upmu$Jy~beam$^{-1}$). At 1.2\arcsec, the highest RMS noise of 53.1~$\upmu$Jy~beam$^{-1}$ is found in facet~39.

\section{Resolution comparison}\label{resolution_comparison}

\begin{figure}[htbp]
 \centering
\includegraphics[width=0.95\linewidth]{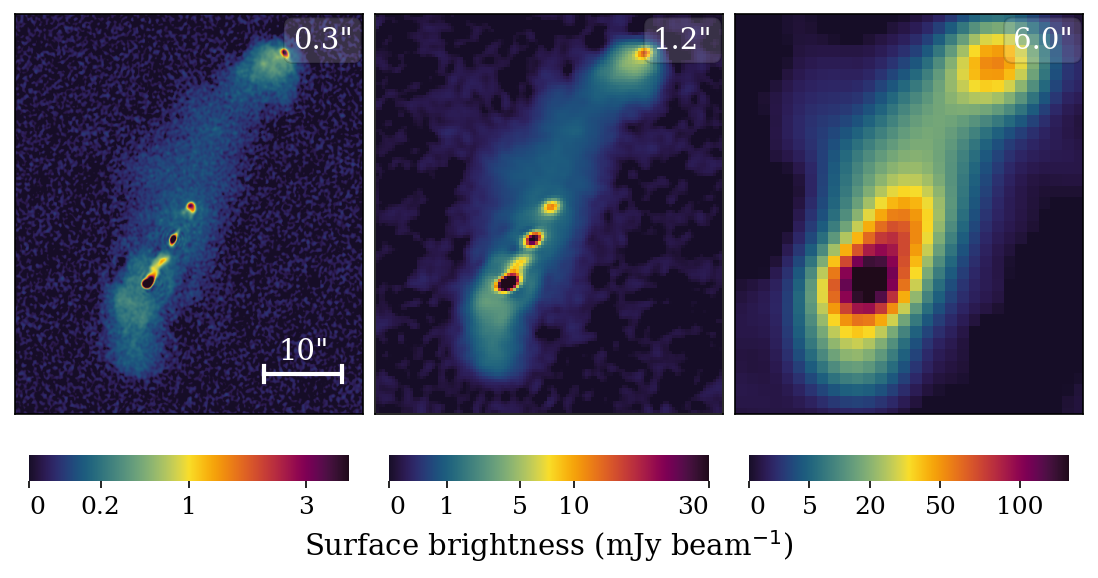}
\includegraphics[width=0.95\linewidth]{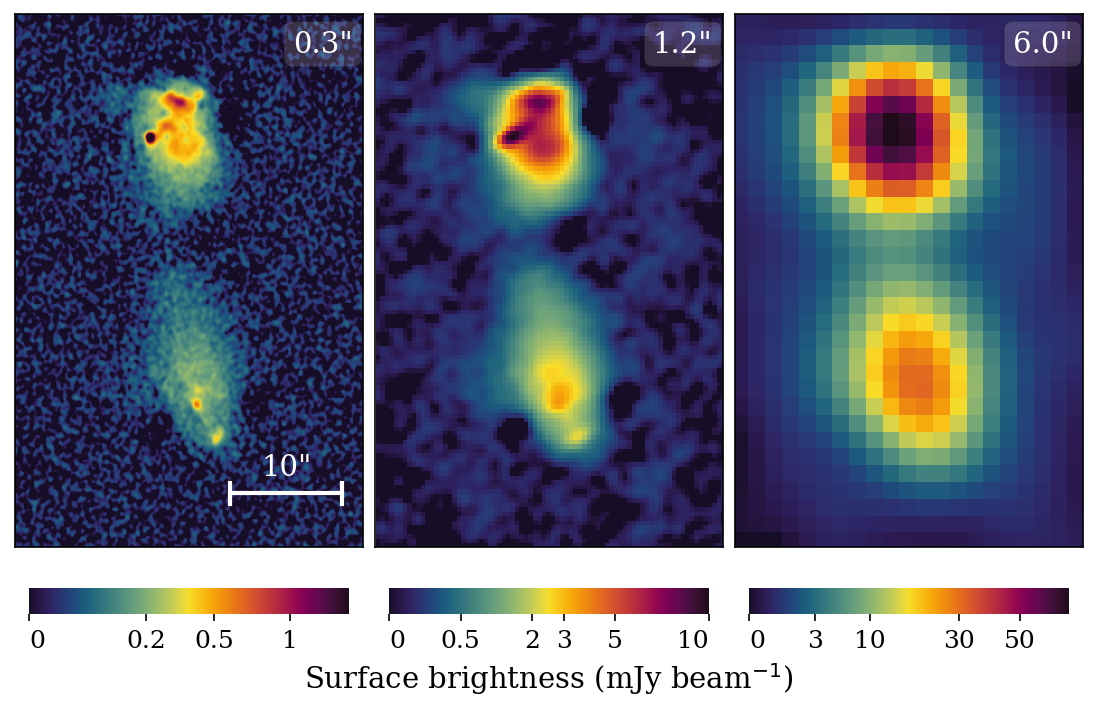}
\includegraphics[width=0.95\linewidth]{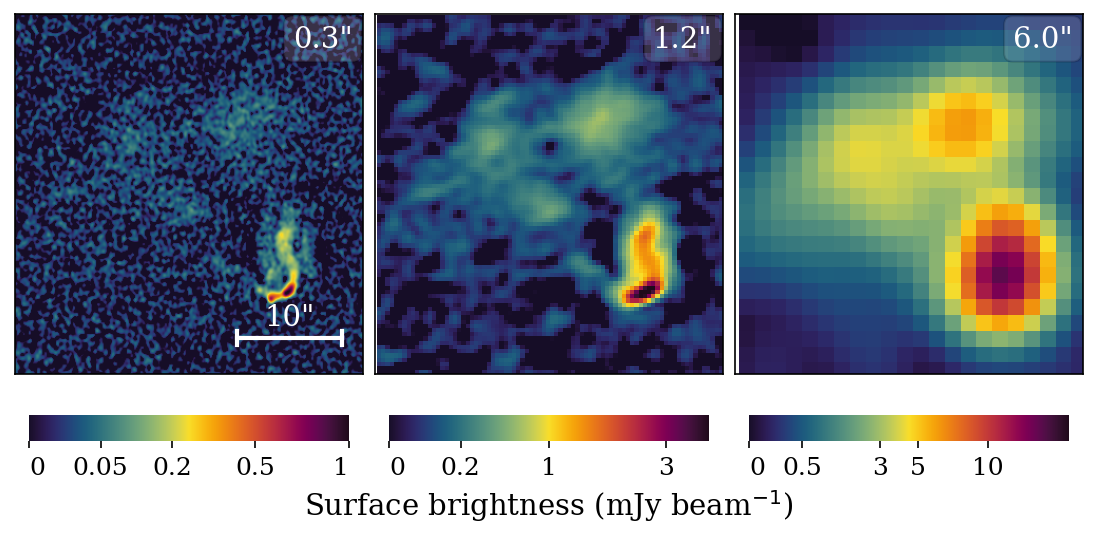}
\includegraphics[width=0.95\linewidth]{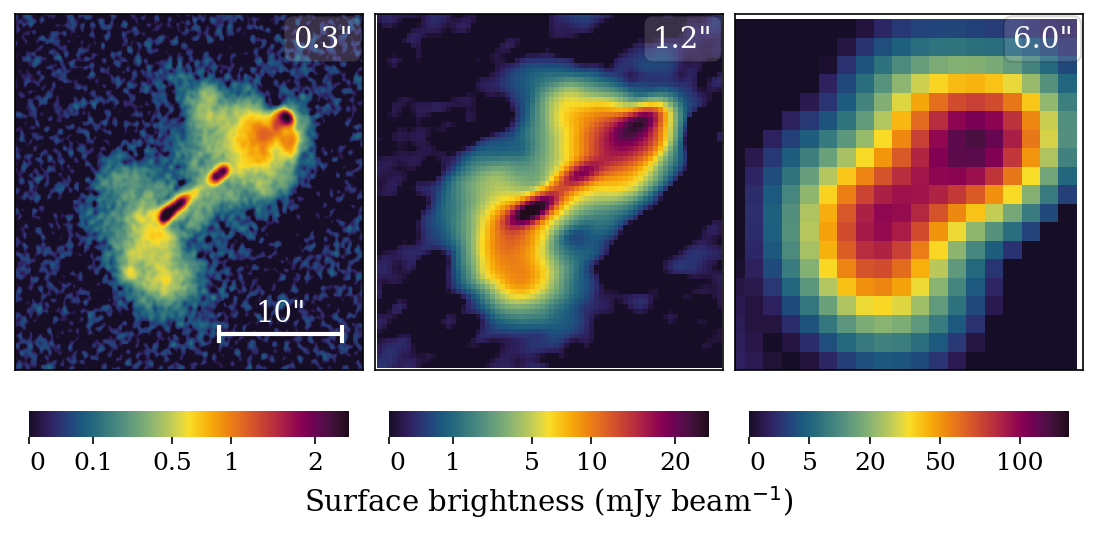}
\includegraphics[width=0.95\linewidth]{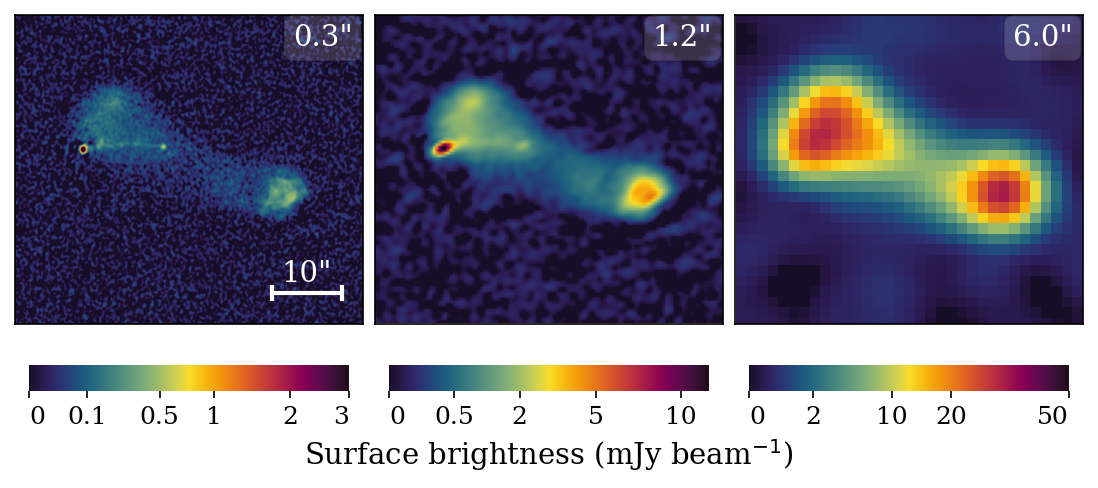}
  \caption{LOFAR images of five sources at 0.3\arcsec, 1.2\arcsec\ and 6.0\arcsec\ resolution (left to right), on a common field of view per row. The scale bar marks 10\arcsec. Colour scales are in mJy~beam$^{-1}$ with a square-root stretch.}
\label{fig:rescomparison}
\end{figure}

To illustrate how the different resolutions complement each other, Figure~\ref{fig:rescomparison} shows five extended radio sources from our field at 0.3\arcsec\ and 1.2\arcsec\ resolution, together with the 6\arcsec\ image from \citet{bondi2024}. Each row shows the same sky area at all three resolutions, with an independent colour scale per panel to show the full dynamic range at each resolution.

The 0.3\arcsec\ images resolve compact structures, such as cores, jet knots, and hotspots, that are blended into one or two components at 6\arcsec. In the first and fourth rows, the 0.3\arcsec\ images reveal chains of compact knots along the jet axis, which appear as a smooth elongated structure at 6\arcsec. In the second and fifth rows, compact hotspots and the brightest parts of the lobes are clearly separated at 0.3\arcsec, while the 6\arcsec\ images only show two blended components. The 1.2\arcsec\ images form an intermediate regime which retains much of the morphological detail of the 0.3\arcsec\ images while recovering more of the diffuse emission, owing to their better surface brightness sensitivity. These examples, and those previously presented in other deep field papers \citep[e.g.][]{dejong2024a, dejong2026, escott2026}, demonstrate the value of the multi-resolution catalogue described in Section~\ref{sec:catalogue}, where the highest resolutions identify the compact components and the lower resolutions trace the extended emission of the same sources.

\FloatBarrier
\section{Flux density scale}\label{sec:fluxscale}

\begin{figure*}
 \centering
\includegraphics[width=1.0\linewidth]{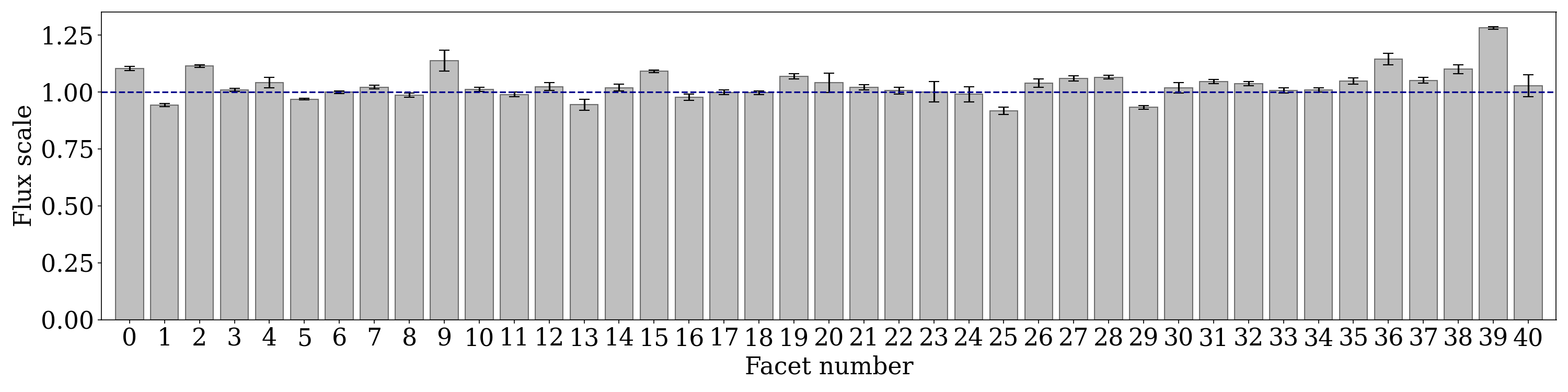}
  \caption{Flux ratios between sources detected in the 6\arcsec~image corresponding to the data released in this work and sources detected in the 6\arcsec~image from \cite{bondi2024}. Bars show the median ratio per facet, with uncertainties given by the standard error of the median, obtained by bootstrap resampling with each flux density perturbed within the uncertainty reported by \texttt{PyBDSF}.}
\label{fig:fluxscale}
\end{figure*}

Although the sky model images of our DI calibrator were forced onto a common global flux density scale, as described in detail in Appendix \ref{sec:dical}, the flux density scale can still vary between facets because amplitude corrections are derived per facet during the DD calibration. To correct for these residual offsets, we followed the approach of \citet{dejong2026} and aligned the flux density scale of each facet individually to the fully calibrated LOFAR 6\arcsec~image from \cite{bondi2024}, whose flux density scale was set using external catalogues following the method of \cite{sabater2021}.

To derive the corrections, we imaged our data at 6\arcsec~resolution and performed source finding with \texttt{PyBDSF}. From the resulting catalogue we selected high-SNR point sources by requiring that a source is labelled as a single component by \texttt{PyBDSF}, has a peak intensity of at least 10 times the local RMS, and has an integrated flux density five times larger than the reported (from \texttt{PyBDSF}) measurement error. This catalogue was then cross-matched with the one from \cite{bondi2024},\footnote{The new images and catalogues were not yet released by Shimwell et al. (subm.) at the time we were working on the flux density scale. However, their flux density scale was also aligned with \cite{bondi2024}.} after applying the same selection criteria. We calculated the median flux density scale offset between the two catalogues per facet, as shown in Figure \ref{fig:fluxscale}. Most facets show only small offsets, but a few facets deviate more than 10\%. The largest offset is from facet 39 which deviates by $29\pm2$\%. This facet corresponds to a fainter calibrator source, which received the largest amplitude corrections for in particular the most distant international stations compared to calibrators from other facets during DD calibration. We applied a flux density correction for each facet using the median offsets. After applying them, the flux density scale ratio between our data and that of \cite{bondi2024} is $1.00\pm0.01$.

These corrections tie our measurements to the flux density scale of \citet{bondi2024}, rather than providing an independent absolute calibration. Since \citet{bondi2024} validated their scale against external surveys spanning a wide frequency range, we expect any remaining calibration errors in our flux densities to be well within the $\sim$10\% systematic uncertainty of the absolute LOFAR flux density scale \citep{shimwell2022}.

\FloatBarrier
\section{\Euclid\ Q1 catalogue query}\label{app:euclid_query}

The \Euclid\ Q1 sources used for the astrometric validation in our FoV of the EDFN were retrieved with the query shown in Listing~\ref{lst:euclidquery} from the \Euclid\ Science Archive \citep{euclid_sas}.\footnote{\url{https://eas.esac.esa.int/sas}} This means that we select sources that are not flagged as spurious, have reliable photometric measurements, are not classified as stars by the photometric-redshift classification, and have a SNR above 3 in the detection band.

\noindent
\begin{minipage}{\linewidth}
\begin{lstlisting}[caption={Query used to retrieve the \Euclid\ Q1 sources in the LOFAR EDFN field.}, label={lst:euclidquery}, breaklines=true, basicstyle=\ttfamily\scriptsize]
SELECT mer.right_ascension, mer.declination, mer.object_id,
       mer.vis_det, mer.flag_vis, mer.flag_y, mer.flag_j, mer.flag_h,
       mer.flag_nir_stack, mer.det_quality_flag,
       mer.flux_detection_total, mer.fluxerr_detection_total,
       mer.flux_y_templfit, mer.fluxerr_y_templfit,
       mer.flux_j_templfit, mer.fluxerr_j_templfit,
       mer.flux_h_templfit, mer.fluxerr_h_templfit,
       mer.ellipticity, mer.ellipticity_err,
       class.phz_classification
FROM catalogue.mer_catalogue AS mer
JOIN catalogue.mer_morphology AS morph ON mer.object_id=morph.object_id
JOIN catalogue.phz_classification AS class ON mer.object_id=class.object_id
WHERE (declination > 64.70 AND declination < 67.30)
  AND (right_ascension > 266.36 AND right_ascension < 273.08)
  AND (spurious_flag = 0)
  AND (det_quality_flag = 0)
  AND (vis_det = 1)
  AND (class.phz_classification != 1)
  AND (mer.flux_detection_total > 0.)
  AND (mer.flux_detection_total / mer.fluxerr_detection_total > 3.0)
\end{lstlisting}
\end{minipage}

\section{Additional images of linearly polarised sources}\label{app:polarisation}

\begin{figure}[htbp]
 \centering
\includegraphics[width=0.9\linewidth]{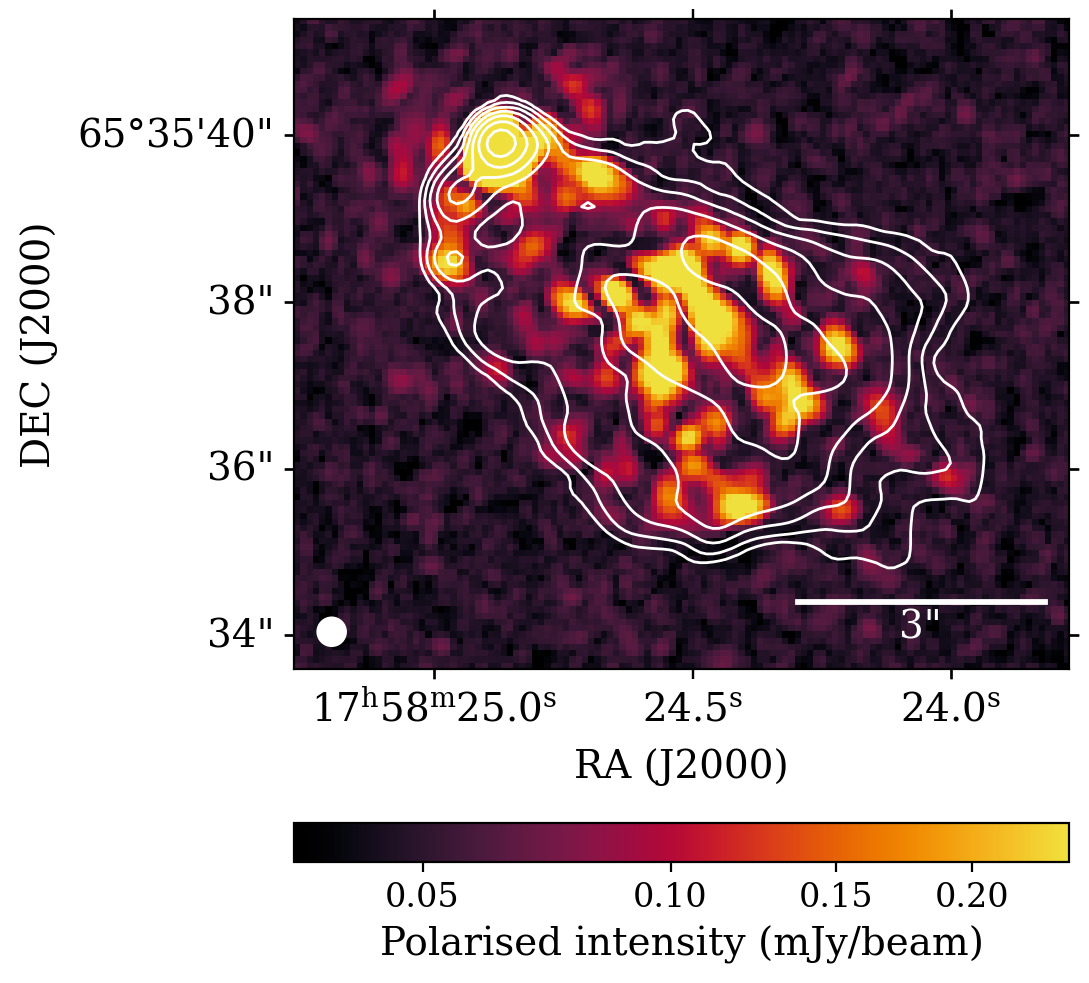}
  \caption{Polarised intensity map of ILTJ175824.6+653537 with Stokes I contours with levels 20 $\times$ $\sigma_{\text{RMS}}$ $[1,2,4,8,16,32,...]$, where $\sigma_{\text{RMS}}$ = 15.9 $\upmu$Jy~beam$^{-1}$. The beam size is indicated in the bottom-left corner. The colour map was generated with \texttt{CMasher} \citep{cmasher}.}
\label{fig:maxPI_image_polcal}
\end{figure}

Figure~\ref{fig:maxPI_image_polcal} shows the polarised intensity map of ILTJ175824.6+653537, the source used for the polarisation alignment in Section~\ref{sec:polcal}, with Stokes~I contours overlaid in white. Polarised emission is detected across most of the lobe, with the brightest polarised intensity found in the compact component at the north-eastern edge and in several patches towards the centre of the lobe.

\begin{figure*}[htbp]
 \centering
\includegraphics[width=0.38\linewidth]{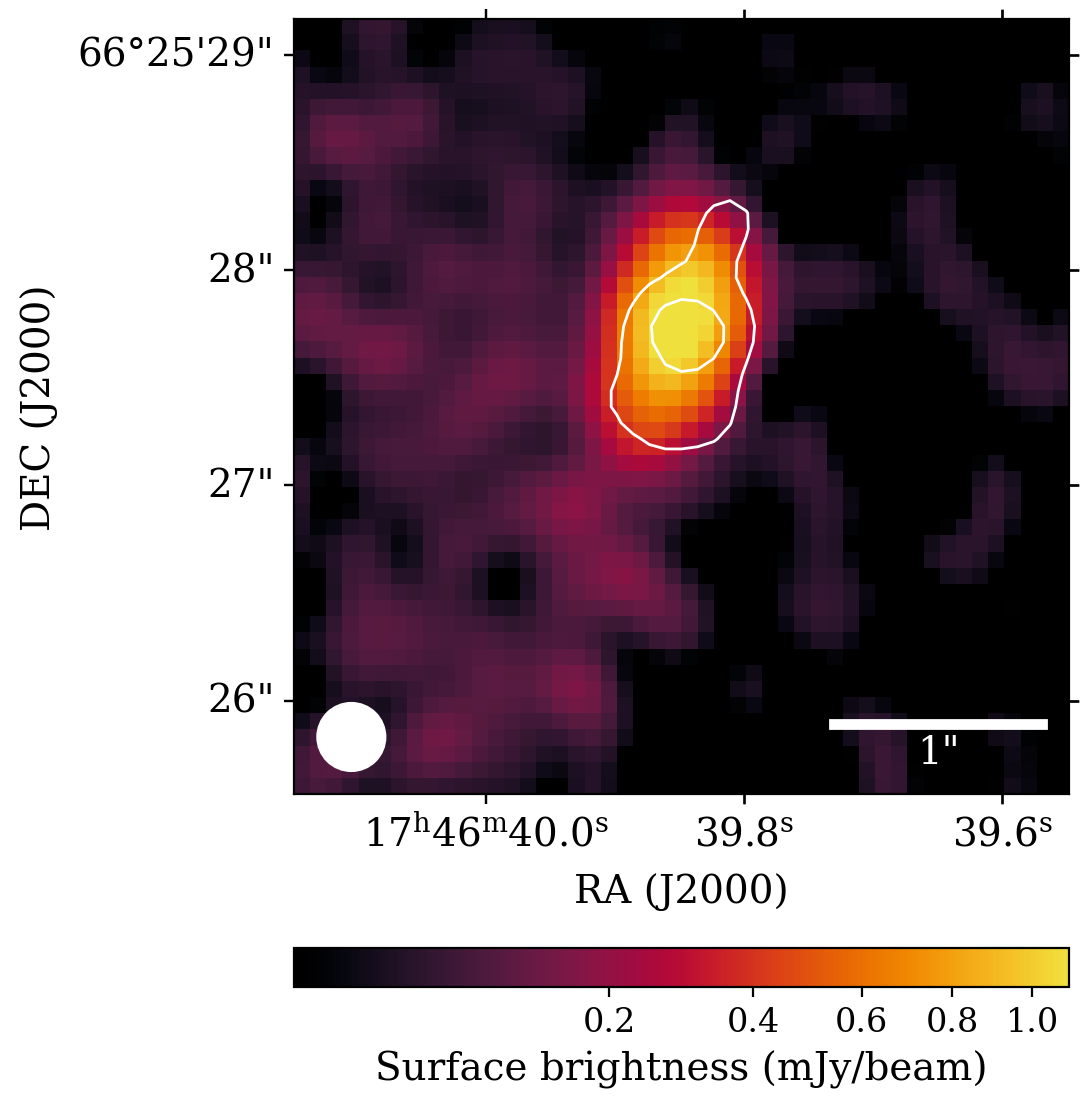}
\includegraphics[width=0.38\linewidth]{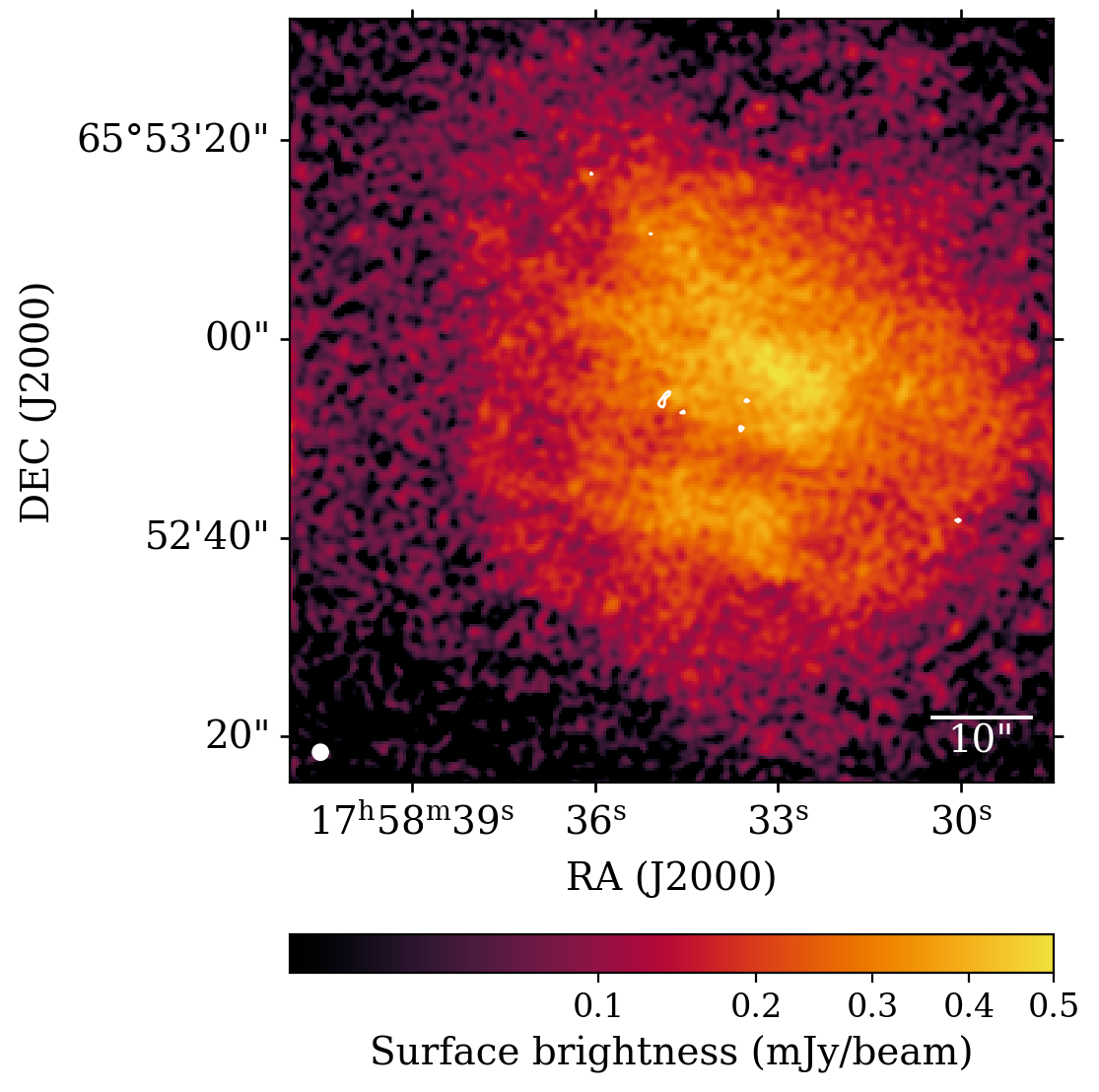}
\includegraphics[width=0.38\linewidth]{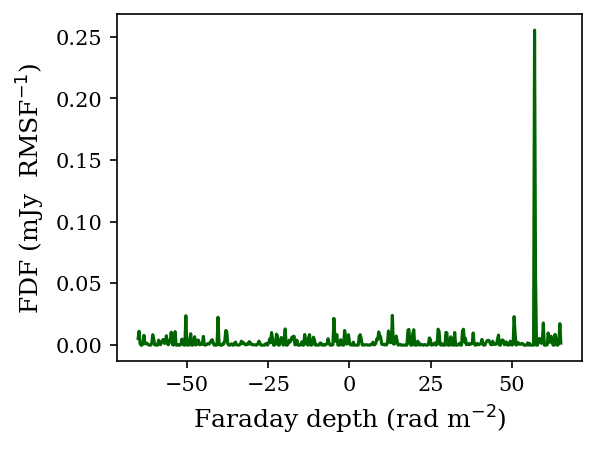}
\includegraphics[width=0.38\linewidth]{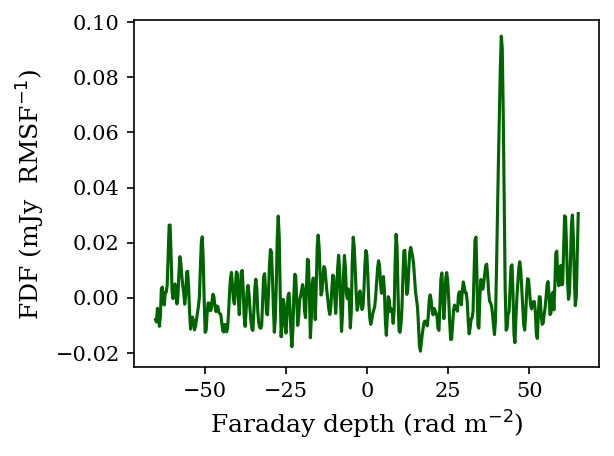}
  \caption{Linearly polarised detections of ILTJ174640.23+662528.6 (left) and ILTJ175834.71+655253.9 (right). \textit{Upper panels:} Stokes~I images overlaid with white polarised intensity contours at $\{1, 2, 4, 8, \ldots\} \times 8\,\sigma_{\text{P}}$, where $\sigma_{\text{P}}$ is the RMS in the linear polarisation images. The beam size is indicated in the bottom-left corner. \textit{Lower panels:} the corresponding Faraday dispersion functions (FDFs) on the peak polarised intensity area. The colour map was generated with \texttt{CMasher} \citep{cmasher}.}
\label{fig:polsources}
\end{figure*}

Figure \ref{fig:polsources} shows the two linearly polarised sources detected in the LOFAR RM grid \citep{sullivan2023}. The lowest contour level of $8\,\sigma_{\rm P}$ was chosen to stay well above the false-detection level of peaks in the polarised intensity cube across the searched Faraday depth range \citep{george2012}. The left-hand source is compact and strongly detected in linearly polarised intensity. The right-hand source is a fainter, more diffuse southern lobe, whose polarised emission is limited to a small peak slightly offset from the lobe centre.

\end{document}